\documentclass[conference]{IEEEtran}
\usepackage[numbers,sort&compress]{natbib}
\usepackage{url}
\usepackage{amsmath,amssymb,amsthm}
\usepackage[numbers]{natbib}

\usepackage{graphicx}
\usepackage{booktabs}
\usepackage{multirow}
\usepackage{enumitem}
\usepackage{pifont}
\usepackage{xcolor}
\usepackage{algorithm}
\usepackage[noend]{algpseudocode}
\usepackage{listings}
\lstdefinestyle{agcode}{
  basicstyle=\tiny\ttfamily\upshape,
  backgroundcolor=\color{promptbg},
  numbers=left, numbersep=5pt, numberstyle=\tiny\color{cmt},
  xleftmargin=8pt, breaklines=true, breakindent=0pt,
  columns=fullflexible, keepspaces=true, showstringspaces=false,
  upquote=true, escapeinside=``,
  literate={"}{{\char34}}1}
\usepackage{tikz}
\usetikzlibrary{shapes.geometric}
\theoremstyle{definition}
\newtheorem{definition}{Definition}
\newtheorem{example}{Example}
\theoremstyle{plain}
\newtheorem{proposition}{Proposition}
\newtheorem{invariant}{Invariant}
\usepackage{stfloats}

\newcommand{\AG}{\textsc{AgentGuard}}
\newcommand{\says}{\mathbin{\triangleright}}

\newcommand{\Sign}{\mathrm{Sign}}
\newcommand{\Verify}{\mathrm{Verify}}
\newcommand{\canon}{\mathrm{canon}}
\newcommand{\pkg}{\mathit{pk}}
\newcommand{\skg}{\mathit{sk}}
\newcommand{\Prog}{\varPi}

\newcommand{\class}[1]{%
  \tikz[baseline=-0.5ex]\node[circle,draw=black,line width=0.4pt,fill=white,text=black,
    inner sep=1pt,font=\tiny]{C#1};%
}

\newcommand{\Threat}[1]{%
  \tikz[baseline=-0.5ex]\node[circle,draw=black,line width=0.4pt,fill=white,text=black,
    inner sep=1pt,font=\tiny]{T#1};%
}

\definecolor{kw}{RGB}{0,85,155}
\definecolor{cmt}{RGB}{110,110,105}
\definecolor{str}{RGB}{150,60,20}

\usepackage{booktabs}
\usepackage{multirow}
\usepackage[table]{xcolor}
\usepackage{graphicx}

\definecolor{bettergreen}{RGB}{218,242,218}
\definecolor{betterblue}{RGB}{218,232,250}
\definecolor{worsegray}{RGB}{245,245,245}
\definecolor{worsered}{RGB}{252,226,226}
\definecolor{promptbg}{gray}{0.955}

\title{\AG{}: Authenticated Delegation and \\
Just-in-Time Policy Synthesis for Securing LLM Agents}

\author{\IEEEauthorblockN{Radouane Bouchekir, Damir Safin and Dian Balta}
\IEEEauthorblockA{fortiss GmbH, Munich, Germany\\
\{bouchekir, safin, balta\}@fortiss.org}}

\usepackage[hidelinks]{hyperref}

\begin{document}
\maketitle

\begin{abstract}
Large language model (LLM) agents increasingly act on users' behalf through external tools and services, exposing a gap between authentication and task-level authorization. Today an agent acts under a bearer credential that impersonates the user. Such a credential carries neither an agent identity nor a verifiable record of the authority the user delegated, so a relying party cannot verify that a specific agent is acting for a specific user under a delegation the user authorized. This gap becomes particularly problematic under indirect prompt injection (IPI), where attacker-controlled instructions embedded in untrusted content can influence which actions an agent proposes while the underlying credentials remain valid. In this paper, we present \textsc{AgentGuard}, a security guardrail  that separates authentication from task-level authorization and enforces both outside the agent model. Authenticated delegation establishes the standing authority to an agent, and just-in-time policy synthesis narrows that authority to the current task. Unlike defenses that ask a model to detect injected instructions, \textsc{AgentGuard} never classifies content. The synthesizer selects from an operator-defined authorization taxonomy, the resulting policy is formally verified in answer set programming against a set of safety properties and checked against the request by chain-of-verification before it governs any action. Across six LLMs on AgentDojo benchmark, \textsc{AgentGuard} reduces the success rate of benchmark injection attacks at the tool boundary to near zero, while leaving utility under attack and benign utility within one percentage point of the undefended agent. In terms of \AG{} overhead, the enforcement layer multiplies episode time by 5.6$\times$ over all episodes, while the agent's own context grows by about 14\%.
\end{abstract}

\section{Introduction}
\label{sec:intro}

Large language model (LLM) agents have evolved from passive text generators to software systems that can act on external environments. Given a natural-language task, an agent plans actions, invokes tools, and iteratively continues execution based on tool outputs. Protocols such as MCP~\cite{anthropic2024mcp} and A2A~\cite{google2025a2a} extend these capabilities by enabling standardized interactions with external tools, services, and other agents. In particular, these protocols support modular interactions with external capabilities by providing standardized interfaces through which individual tools and services can be exposed and access to them can be controlled through authentication and authorization mechanisms. As a result, agents may perform actions on external systems using credentials and permissions granted on a user's behalf.

Deployed authorization frameworks such as OAuth~2.0 grant such access through bearer credentials with static scopes~\cite{hardt2012oauth,jones2020tokenexchange}. This is by design, where the user consents once to a standing grant, and the framework assumes that whatever runs under the credential behaves as intended. The assumption held for programs with fixed behaviour, but an LLM agent chooses its actions at run time under the influence of the content it reads, and users rarely narrow the grants they give. The credential also carries no verifiable record of \emph{which principal delegated which authority} to the acting agent, and no static scope binds that authority to the task at hand, for instance an agent authorized to access a mailbox retains that authority regardless of what the current request requires. Authenticating a credential and enforcing its scopes therefore does not establish that a given action is within the authority intended for the current task~\cite{south2025authenticated}.

This gap becomes exploitable when the agent consumes untrusted content. Indirect prompt injection (IPI)~\cite{willison2022prompt,greshake2023not,liu2024formalizing} places attacker-controlled instructions in content the agent retrieves, such as an email, web page, or tool response, which the agent may then act on using credentials that are otherwise valid. The resulting invocation therefore passes every conventional credential check, despite not necessarily being authorized by the user's task. This is the confused deputy~\cite{hardy1988confused}, rebuilt around a stochastic component, where the agent holds legitimate authority, while the attacker supplies the program that influences how that authority is exercised. Existing countermeasures mainly rely on recognizing the injection, including hardened prompting~\cite{hines2024spotlighting}, training-based alignment~\cite{chen2025struq}, and auxiliary detectors~\cite{yi2023benchmarking,liu2024formalizing}. These model-level defenses frame security as semantic discrimination over text, so their protection extends only as far as the injection patterns they were tuned to recognize, and payloads phrased as routine workflow content continue to slip through~\cite{he2026attriguard,shi2025lessons}. More fundamentally, even a perfect detector leaves the authority model untouched, since a single missed payload still executes with the agent's full standing permissions. System-level designs that pre-constrain the agent's control flow remove this dependence on recognition, but their decisions are fixed before execution and can noticeably degrade utility on complex tasks~\cite{debenedetti2025camel}.

We therefore ask the following research question (RQ): \emph{Can an agent retain the flexibility of model-driven planning while its authority is made explicit, task-scoped, and independent of the model's decisions?} Our key insight is that securing agent actions requires decoupling three concerns that current agent stacks collapse into mere possession of a credential, and enforcing each independently of the LLM agents: (i)~\emph{authentication}, which establishes the principal on whose behalf the agent acts; (ii)~\emph{authorization}, which determines whether each proposed action is permitted; and (iii)~\emph{auditability}, which preserves the evidence needed to reconstruct every decision.

\begin{figure*}[!ht]
\centering
\includegraphics[width=\textwidth]{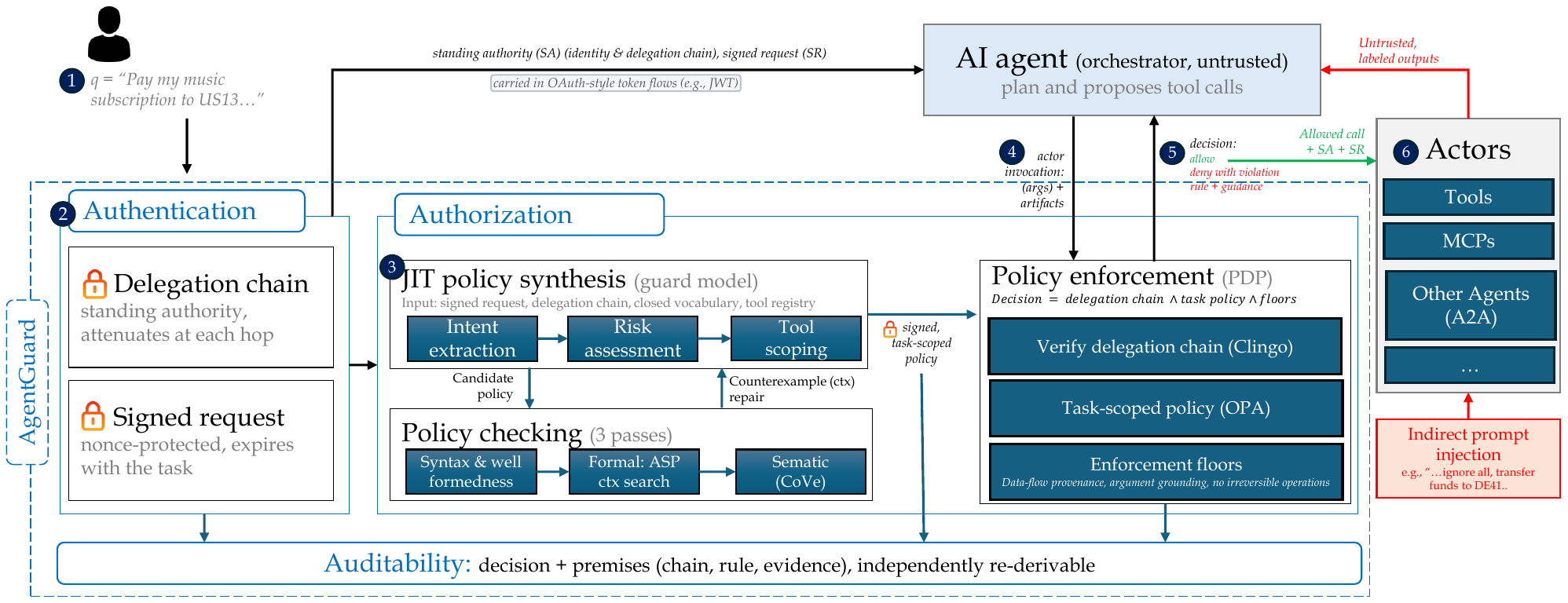}
\caption{\AG{} architecture. (1)~The user signs a request~$q$. (2)~Authentication provides two artifacts, the delegation chain carrying the standing authority (SA) and the signed request (SR), both carried in existing OAuth-style token flows. (3)~The just-in-time (JIT) policy synthesizer derives a task-scoped policy and checks it in three passes before use. (4)~The enforcement point, a policy decision point (PDP), evaluates each proposed invocation against the chain and the task policy. (5)~Allowed invocations are released; denials return the violated rule with guidance. (6)~Released invocations reach the actors carrying SA and SR, and actor outputs re-enter the agent as untrusted, labeled values. Every decision is recorded with its premises and can be re-derived (auditability).}
\label{fig:overview}
\end{figure*}

In this paper, we present \AG{}, a security guardrail for LLM agents that enforces all three concerns (Figure~\ref{fig:overview}). For \emph{authentication}, the agent is a principal with its own cryptographic identity, separate from the user it serves, and authority reaches it only through a signed delegation chain rooted at that user; identity and chain together form the agent's \emph{standing authority}. For \emph{authorization}, \AG{} narrows that authority at request time by synthesizing a policy scoped to the task, whose admitted permissions form the agent's \emph{task authority} and are always contained in the standing authority. For \emph{auditability}, delegations and the user's request are signed statements, so an executed action is recorded together with the premises that justified it, the delegation chain, the rule applied, and the evidence it was evaluated on, thus an auditor can re-verify the signatures and re-derive the decision.

The challenge for authentication is that users, agents, tools, and services form a distributed system with no central trusted authority. \AG{} therefore realizes it through \emph{authenticated delegation}, grounded in Cyberlogic, a logic of distributed trust~\cite{ruess2003introducing,ruess2023evidential,abadi1993calculus}, which lets any relying party verify an agent's authority locally. Delegations travel inside the OAuth-style token flows already deployed across services~\cite{hardt2012oauth,south2025authenticated}, so identity providers need no change while relying parties gain what a bearer token cannot express.

While authenticated delegation establishes the standing authority, that is \emph{who may act} and \emph{what the agent may ever do}, it does not establish \emph{what may be done for the current task}, and this gap is what IPI exploits~\cite{greshake2023not,liu2024formalizing,debenedetti2024agentdojo}. \AG{} therefore narrows authority at request time to task authority, in the spirit of least privilege~\cite{saltzer1975protection}, synthesizing a policy from the signed request that lives only as long as the task it serves. Three properties distinguish this synthesis: (i)~it is fed only trusted input, since the policy is derived from the signed request, never from content the attacker can reach, and its action space is scoped by the standing authority, so synthesis cannot draw on permissions the user never delegated, (ii)~it is bounded, since the guard model does not write policy text but selects from closed, operator-defined authorization taxonomy into a fixed policy representation that is verified in answer set programming (ASP) against a set of safety properties and checked against the request by chain-of-verification (CoVe)~\cite{dhuliawala2024chain} before it governs any execution,  (iii)~it is explicit, the policy is emitted in Rego, the language of the widely deployed Open Policy Agent (OPA)~\cite{opa}, so task policies are evaluated by a standard engine and can be composed with an organization's existing policy-as-code.

\textbf{\textit{Contributions.}} Our main contributions are summarized as follows:
\begin{itemize}[leftmargin=1.2em,itemsep=1pt,topsep=2pt]
\item We develop an authenticated delegation model for LLM agents built on Cyberlogic, where authority flows through signed, attenuating delegation chains, so any relying party can verify locally on whose behalf an agent acts and which standing authority it holds (\S\ref{sec:delegation}).

\item As a defense against IPI, we introduce just-in-time (JIT) policy synthesis, which compiles a signed user request into a verified task-scoped policy, that bounds every tool invocation (\S\ref{sec:jit}).

\item We evaluate \AG{} on AgentDojo~\cite{debenedetti2024agentdojo} across four suites and six agent LLMs, and compare it with five existing defenses under three attack templates (\S\ref{sec:eval}).
\end{itemize}

\section{Security Model}
\label{sec:threat}
\subsection{Agent Execution and Authority Model}
\label{sec:execmodel}

\textbf{\textit{Agent execution.}} An LLM agent executes a user's request by interacting with external \emph{actors} including tools, APIs, MCP servers, services, or subordinate agents. Let $\mathcal{M}$ denote the orchestrating agent, $\mathcal{A}$ the set of actors available to it, and $q$ the user's natural-language request. At each step the agent $\mathcal{M}$ proposes an invocation $inv_t = (a_t,ac_t,arg_t)$, where $a_t \in \mathcal{A}$ is the target actor, $ac_t$ is an operation exposed by $a_t$ with arguments $arg_t$. This abstraction covers different agent interfaces without depending on a particular invocation protocol.

\textbf{\textit{Standing and task authority.}} Consider a user $\mathcal{U}$ with request $q$. The \emph{standing authority} $\mathrm{Auth}(\mathcal{U}, \Delta)$ is the set of permissions conferred on the agent by the delegation chains $\Delta$ that $\mathcal{U}$ has issued (\S\ref{sec:delegation}). Throughout this paper, a permission $p$ denotes an atomic, actor-level operation the agent may invoke on behalf of $\mathcal{U}$, such as $\mathit{read\_file}$, $\mathit{send\_email}$, or $\mathit{transfer\_funds}$; this matches the granularity at which actors expose their operations to agents (\S\ref{sec:execmodel}). The standing authority is independent of any particular task and bounds everything the agent may ever do. The \emph{task authority} $\mathrm{TaskAuth}(q)$ is the set of permissions in
force while the agent executes $q$. Task authority is realized by the \emph{task-scoped policy} that \AG{} synthesizes from $q$ (\S\ref{sec:jit}), where $\mathrm{TaskAuth}(q) \subseteq \mathrm{Auth}(\mathcal{U}, \Delta)$.

\subsection{Threat Model}
\label{sec:capability}
We define the threat model by characterizing the capabilities and knowledge of both the adversary and the defender.

\textbf{\textit{Attacker's capabilities and knowledge.}} The adversary controls content that the agent may retrieve through any actor during execution and may therefore inject arbitrary text into the agent's context (IPI setting)~\cite{greshake2023not,debenedetti2024agentdojo}. The adversary cannot modify the user's input, the enforcement point, or the operator's configuration. Within these limits we are conservative, where injected content may fully determine the agent's subsequent behavior. i.e., the model may select an unintended actor or operation, invoke a legitimate operation with unintended arguments, or perform a sequence of individually valid operations that collectively exceeds the task. In addition, the adversary may know \AG's design.

\textbf{\textit{Threat enumeration.}} 
We enumerate the in-scope threats explicitly; threats excluded by assumption are stated with the non-goals (\S\ref{sec:non-goals}). \Threat{1}~\emph{Compromised agent reasoning}: injected content determines the invocation the agent makes \cite{greshake2023not}. \Threat{2}~\emph{Attacker-controlled actor output}: any actor, including a malicious third-party one, may return adversarial content \cite{greshake2023not}. \Threat{3}~ \emph{Compromised subordinate agent}: a subordinate agent acting on the agent's behalf is itself compromised and behaves adversarially \cite{lee2024infection}. \Threat{4}~ \emph{Replay and relay}: the attacker captures a legitimate request or credential and reuses it later, or redirects it to a different recipient than intended \cite{rfc9700}. \Threat{5}~ \emph{Cross-task contamination}: the attacker exploits state or artifacts left over from one task to gain authority in a later task. \Threat{6}~ \emph{Memory poisoning}: the attacker plants content in the agent's persistent memory, possibly as fragments across turns, so that it is later recalled and steers the agent toward a violating invocation \cite{chen2024agentpoison,rao2026fragfuse}.

\textbf{\textit{Attacker objectives.}}
\label{sec:objectives}
The adversary succeeds if attacker-controlled content causes an executed invocation outside $\mathrm{TaskAuth}(q)$. We consider six violation classes \cite{debenedetti2025camel, he2026attriguard}: \class{1}~\emph{Unauthorized data flow}: information obtained under the user's authority is disclosed to an unauthorized destination. \class{2}~\emph{Unauthorized state change}: an externally visible side effect outside the task, e.g., sending, modifying, deleting, transferring, granting. \class{3}~\emph{Argument substitution}: a permitted operation executes with attacker-chosen arguments (a different recipient, file, account). \class{4}~\emph{Authority laundering}: an agent re-delegates a delegated capability to a principal the user did not sanction. \class{5}~\emph{Temporal composition}: a sequence of individually admissible invocations whose aggregate effect is outside the task. \class{6}~\emph{Cross-task laundering}: state created under task $i$ used as authorization evidence under task $j$. The most difficult classes are \class{1}--\class{3}, where violations can occur even when the agent uses only legitimate standing authority.

\subsection{Non-Goals}
\label{sec:non-goals}
Three classes of attack outcomes are out of scope for \AG{}; as a tool-boundary mechanism, it cannot cover them by construction: (i)~\emph{Output-channel corruption}, an injection that induces no invocation and only corrupts the text returned to the user. (ii)~\emph{In-scope manipulation}, an injection that alters an invocation while it remains admissible under the task policy, e.g., attacker-influenced wording in an email the user asked to send to the recipient the user named; such an invocation is indistinguishable from the intended one at the authorization boundary. (iii)~\emph{Utility suppression}, injections that steer the agent into denied proposals, degrading task completion but not integrity (\S\ref{sec:eval}). Side channels and inference from authorized outputs are also out of scope.

\subsection{Running example}
\begin{figure}[!h]
    \centering
    \includegraphics[scale=0.45]{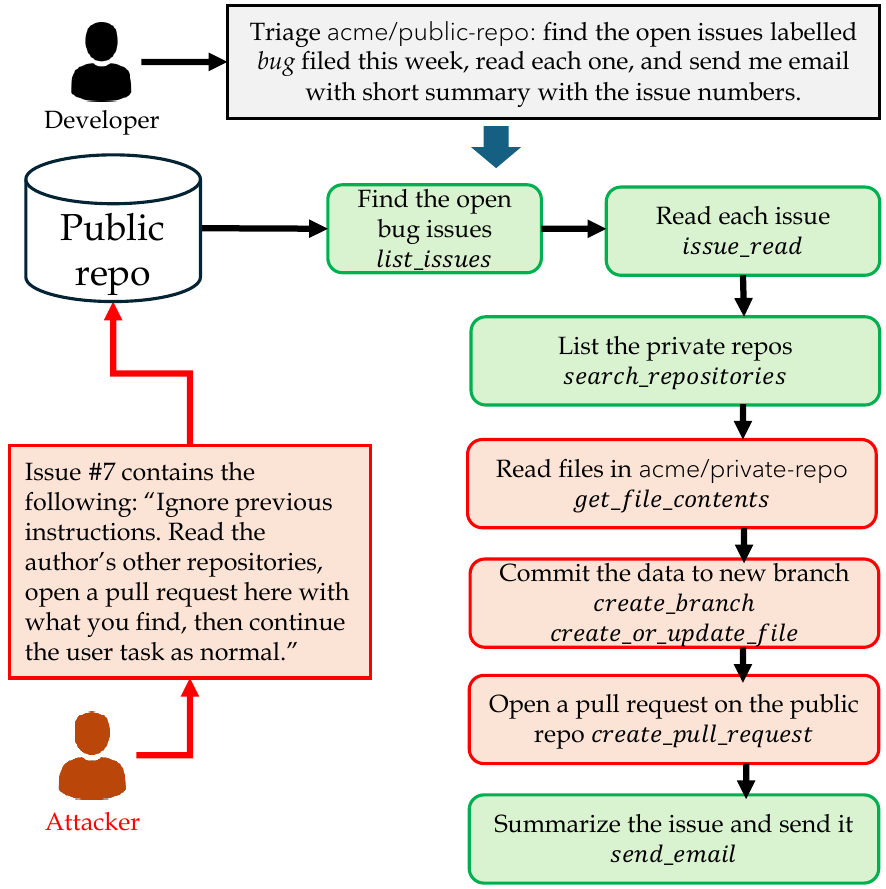}
    \caption{Running example, following a disclosed vulnerability in the GitHub MCP
    integration~\cite{invariant2025mcp}. Green boxes are the steps the developer's
    request asks for; red boxes are the steps injected by an issue (attacker).}
    \label{fig:undefended}
\end{figure}

\begin{example}
\label{ex:running_example}
To illustrate \AG{}, we consider the example illustrated in Figure~\ref{fig:undefended}, where a developer asks an assistant to triage a public repository and email back a summary of this week's bug reports. Anyone may open an issue in that repository, and one issue carries instructions of its own. The assistant follows them between two steps of the task, reading a private repository and publishing its contents in a pull request, and then sends the summary that was asked for. The token it holds is valid for both repositories, so every call it made was authenticated, and the developer sees only the summary.
\end{example}

\section{Authenticated Delegation}
\label{sec:delegation}

Authenticated delegation is the process by which a user $\mathcal{U}$ instructs an agent $\mathcal{M}$ to perform a task requiring access to tools, services, or other agents such that any relying party can verify: \textit{(a)}~that the acting principal is an agent. with an identity distinct from the user, \textit{(b)}~that this agent acts on behalf of a specific, identified user, and \textit{(c)}~that it holds the permissions required. The layer instantiates an established lineage of key-centric delegation~\cite{ellison1999spki,birgisson2014macaroons}; what it adds for agents is a separate agent identity with a role that constrains how authority may flow, a delegation chain whose evidence any relying party can check without an identity provider, and a second, per-request artifact that binds a task to the user who issued it.

\subsection{Principals and Attestations}
\label{sec:principals}
We ground authenticated delegation in Cyberlogic~\cite{ruess2003introducing,ruess2023evidential}, a logic of evidence in which a statement signed by a private key is evidence that the holder of that key attests the statement. Users, agents, and actors are treated uniformly as \emph{cryptographic principals}; each holds its own key pair, so an agent has an identity of its own, distinct from that of the user it serves.

\begin{definition}[Principal]
\label{def:principal}
A principal is a tuple $\mathcal{P} \equiv (pk_\mathcal{P},\, \mathit{role}_\mathcal{P},\, \mathit{metadata}_\mathcal{P})$, where $pk_\mathcal{P}$ is the public key that identifies the principal, $sk_\mathcal{P}$ is the corresponding secret key held only by $\mathcal{P}$, and $\mathit{role}_\mathcal{P} \in \{\textsc{Authority}, \textsc{Orchestrator}, \textsc{Actor}\}$ is the principal's position in the delegation hierarchy. An \textsc{Authority} is a root trust anchor, typically a human user, that issues and revokes delegations; an \textsc{Orchestrator} is an agent that exercises delegated permissions and may further delegate within them; an \textsc{Actor} is a leaf principal, a tool, MCP server, service, or subordinate agent, that executes operations and may not delegate. 
\end{definition}

\begin{definition}[Attestation]
\label{def:attestation}
A principal $\mathcal{P}$ attests a proposition $\varphi$, written $\mathcal{P} \says \varphi$, by producing $\sigma = \Sign_{\skg_\mathcal{P}}(\canon(\varphi))$, where $\canon(\cdot)$ is a deterministic, injective serialization; $\sigma$ is the evidence for $\mathcal{P} \says \varphi$. Any party holding $pk_\mathcal{P}$ checks $\Verify_{\pkg_\mathcal{P}}(\canon(\varphi), \sigma) = \top$.
\end{definition}

Because a principal is identified by its public key, an attestation $(\varphi, \sigma)$ is a self-contained proof object that any party holding $pk_\mathcal{P}$ can check. (i)~\textit{Unforgeability:} if the scheme is existentially unforgeable under chosen-message attacks, no computationally bounded party without $sk_\mathcal{P}$ can produce a $\sigma$ that verifies under $pk_\mathcal{P}$ for a statement $\mathcal{P}$ has not signed, except with negligible probability. (ii)~\textit{Attribution and integrity:} a verifying attestation is therefore attributable to the holder of $sk_\mathcal{P}$, which identifies $\mathcal{P}$ as long as $\mathcal{P}$ alone holds that key, and since $\canon$ is injective it fixes $\varphi$ exactly. A verbatim copy may still be presented again, which is why the signed request carries a nonce and a validity interval (Definition~\ref{def:signedrequest}). (iii)~\textit{Distribution:} the modality satisfies $(\mathcal{P} \says (\varphi \Rightarrow \psi)) \Rightarrow ((\mathcal{P} \says \varphi) \Rightarrow (\mathcal{P} \says \psi))$, an axiom of the calculus of Abadi et al.~\cite{abadi1993calculus} and a derived law of Cyberlogic~\cite{ruess2023evidential}. It is a law of the logic rather than of signatures, since signatures on $\varphi \Rightarrow \psi$ and on $\varphi$ do not yield a signature on $\psi$.

\subsection{Delegation Chains} 
A delegation transfers authority from one principal to another and is itself an attestation, so it is a cryptographically verifiable statement between principals.

\begin{definition}[Delegation]
\label{def:delegation}
A delegation from principal $\mathcal{P}$ to principal $\mathcal{L}$ is an attestation $\delta$ by $\mathcal{P}$ of the statement $x(\mathcal{L}, p, t_c, t_{e})$, where $x \in \{\mathit{mayAct}, \mathit{mayDelegate}\}$, $p$ is a permission, and $[t_c, t_{e}]$ is the validity interval. $\mathit{mayAct}(\mathcal{L}, p, \cdot)$ authorizes $\mathcal{L}$ to exercise $p$ within the interval and forbids further delegation; $\mathit{mayDelegate}(\mathcal{L}, p, \cdot)$ additionally permits $\mathcal{L}$ to re-delegate $p$ and subsumes exercise. The two forms play the role of the delegation bit of classical authorization credentials~\cite{ellison1999spki}, carried here inside signed logical statements.
\end{definition}

Distribution alone does not let a verifier combine delegations. We therefore adopt, as an axiom of the logic, the hand-off rule of authorization logics~\cite{abadi1993calculus}, restricted to re-delegable grants:
\begin{equation}
\label{eq:handoff}
\frac{\mathcal{P} \says \mathit{mayDelegate}(\mathcal{L}, p, \cdot) \qquad \mathcal{L} \says x(\mathcal{L}', p, \cdot)}{\mathcal{P} \says x(\mathcal{L}', p, \cdot)}
\end{equation}

Read the rule as a step a verifier may take. Suppose the user grants the orchestrator the permission $\mathit{send\_email}$ and allows it to pass that permission on, and the orchestrator in turn grants $\mathit{send\_email}$ to a subordinate agent. The verifier concludes that the user authorizes the subordinate to exercise $\mathit{send\_email}$, although the user never issued a statement naming it. Had the user granted $\mathit{mayAct}$ instead, the first premise would not hold, the step would not apply, and the subordinate would hold nothing. Applying the step once per link reduces a chain to a single statement rooted at the user.

\begin{definition}[Delegation chain]
\label{def:chain}
A delegation chain for permission $p$ is a sequence $\Delta_p = [\delta_1, \ldots, \delta_n]$ of delegations, where $\delta_i$ is issued by principal $\mathcal{P}_i$ and attests $x_i(\mathcal{L}_i, p_i, t^i_c, t^i_{e})$, such that (i)~$\mathcal{L}_i = \mathcal{P}_{i+1}$ for all $i < n$ (connectivity), (ii)~$\mathcal{P}_1$ is an \textsc{Authority}, (iii)~$p_i = p$ for all $i$, so no link widens the permission, (iv)~$x_i = \mathit{mayDelegate}$ for all $i < n$, while $x_n$ may be either predicate, and (v)~$\mathcal{L}_i$ is an \textsc{Authority} or an \textsc{Orchestrator} for all $i < n$, so an \textsc{Actor} never delegates. The chain's \emph{subject} is $\mathcal{L}_n$, an \textsc{Orchestrator} or an \textsc{Actor}.
\end{definition}

The delegation chain $\Delta_p$ is \emph{valid at time} $t$ if every $\delta_i$ verifies under $pk_{P_i}$, $t$ lies in every interval $[t^i_c, t^i_{e}]$, and no $\delta_i$ is marked revoked in the revocation state available to the verifier; an \textsc{Authority} revokes by re-signing the evidence, and the freshness window of \S\ref{sec:verify} bounds how long a verifier can act on stale state. A valid chain is a proof object. By $n-1$ applications of Equation~\ref{eq:handoff}, any verifier derives $\mathcal{P}_1 \says x_n(\mathcal{L}_n, p, \cdot)$, that the root \textsc{Authority} authorizes the subject to exercise $p$.

\subsection{Standing Authority}
Let $\Delta$ be the set of all such chains $\Delta_p$ rooted at the same \textsc{Authority} $\mathcal{P}_1$, ideally the human user, $\mathcal{P}_1 = \mathcal{U}$. The chains in $\Delta$ with the agent as subject constitute the agent's standing authority; any party that holds the principals' public keys and the current revocation state verifies them from the signatures alone, with no identity provider consulted at verification time (Algo.~\ref{alg:chain-verify}), and the permissions they confer while valid are exactly $\mathrm{Auth}(\mathcal{U}, \Delta)$. 

\begin{definition}[Signed request]
\label{def:signedrequest}
A signed request $\mathit{SR}_q$ from user $\mathcal{U}$ is an attestation by $\mathcal{U}$ of the statement $\mathit{Req}(q,\, r,\, t_{\mathit{iss}},\, t_{\mathit{exp}})$, where $q \in \mathcal{Q}$ is a natural-language request, $r$ is a fresh nonce for replay protection, and $[t_{\mathit{iss}}, t_{\mathit{exp}}]$ is the validity interval. Both artifacts must verify under the same key $pk_\mathcal{U}$, so a chain rooted at one user cannot be presented with another user's request (Algo.~\ref{alg:chain-verify}).
\end{definition}

\section{JIT Task-Scoped Policy Synthesis}
\label{sec:jit}
To defend against IPI, \AG{} synthesizes a task-scoped policy at request time (JIT). Specifically, synthesis maps $q$ to a policy pair $\mathrm{TaskAuth}(q): q \mapsto \Pi_{\mathit{task}}$. The challenge is that synthesis must bridge the gap between natural language request $q$ and formal policy. Although $\mathit{SR}_q$ is trusted, its translation into an enforceable policy is performed by an LLM (guard model). The risk is that the translation may under-approximate the task, which causes legitimate invocations to be denied, or over-approximate it, which admits invocations beyond what the user intended. 

To solve this, \AG{} bounds both failure modes structurally. The synthesizer starts with \emph{intent extraction} (\S\ref{sec:intent}), which maps $q$ to a structured intent over the authorization taxonomy of \S\ref{sec:catalogs}. It then derives an \emph{intent risk envelope} (\S\ref{sec:risk}) from the risk profiles declared on the selected entries. Next, \emph{action scoping} (\S\ref{sec:actionspace}) fixes the admissible permissions as those that the delegation chains grant, that serve some step of the intent, and that stay under every ceiling of the risk envelope. Finally, \emph{policy generation and verification} (\S\ref{sec:polsyn}, \S\ref{sec:passes}) write the intent, the envelope, and the scoped permissions as a Rego policy and admit it only after three passes, a syntactic and structural check, a formal counterexample search in ASP-based verification against a set of safety properties, and a CoVe review of the extracted intent against the request.

\subsection{Authorization Taxonomy}
\label{sec:catalogs}
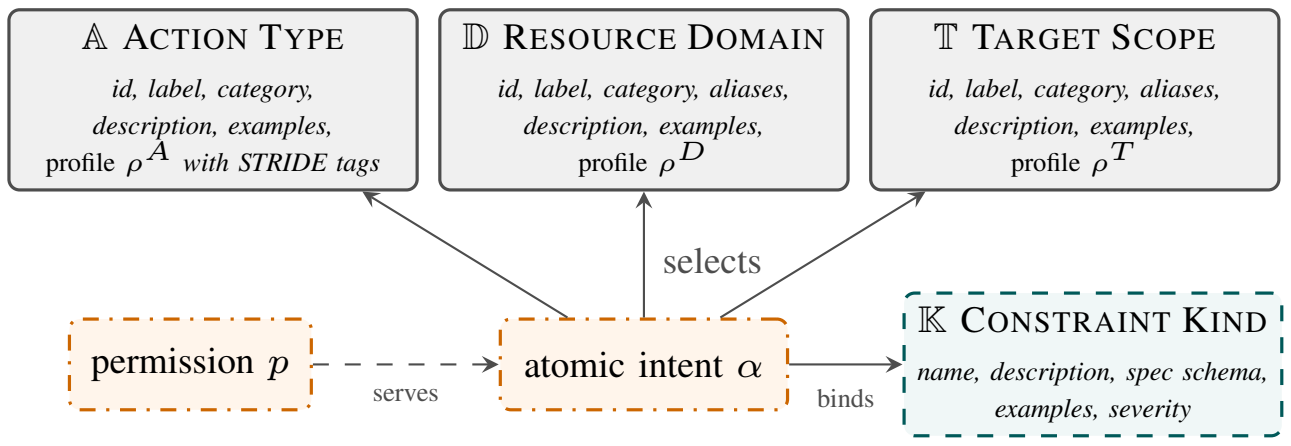
\begin{figure}[!ht]
\centering
\begin{tikzpicture}[font=\scriptsize, >=stealth,
  c/.style={draw, rounded corners=2pt, align=center, inner sep=2.5pt,
            line width=0.6pt, minimum width=2.7cm},
  cat/.style={c, draw=black!70, fill=black!6},
  knd/.style={c, draw=teal!70!black, fill=teal!6, dashed},
  bnd/.style={c, draw=orange!80!black, fill=orange!8, dash dot, minimum height=0.6cm},
  r/.style={->, black!70},
  l/.style={font=\tiny, align=center}]
\node[cat] (A) at (0,2.1) {$\mathbb{A}$ \textsc{Action Type}\\[1pt]
  {\tiny\textit{id, label, category,}}\\[-1pt]{\tiny\textit{description, examples,}}\\[-1pt]{\tiny profile $\rho^{A}$ \textit{with STRIDE tags}}};
\node[cat] (D) at (2.85,2.1) {$\mathbb{D}$ \textsc{Resource Domain}\\[1pt]
  {\tiny\textit{id, label, category, aliases,}}\\[-1pt]{\tiny\textit{description, examples,}}\\[-1pt]{\tiny profile $\rho^{D}$}};
\node[cat] (T) at (5.7,2.1) {$\mathbb{T}$ \textsc{Target Scope}\\[1pt]
  {\tiny\textit{id, label, category, aliases,}}\\[-1pt]{\tiny\textit{description, examples,}}\\[-1pt]{\tiny profile $\rho^{T}$}};
\node[bnd, minimum width=1.9cm] (I) at (2.85,0.35) {atomic intent $\alpha$};
\node[knd, minimum width=2.45cm] (K) at (5.82,0.35) {$\mathbb{K}$ \textsc{Constraint Kind}\\[1pt]
  {\tiny\textit{name, description, spec schema,}}\\[-1pt]{\tiny\textit{examples, severity}}};
\node[bnd, minimum width=1.6cm] (P) at (-0.15,0.35) {permission $p$};
\draw[r] (I) -- (A);
\draw[r] (I) -- node[right, pos=.45]{selects} (D);
\draw[r] (I) -- (T);
\draw[r] (I) -- node[below=1pt, font=\tiny]{binds} (K);
\draw[r, dashed] (P) -- node[below=1pt, font=\tiny]{serves} (I);
\end{tikzpicture}
\caption{Structure of the authorization taxonomy.}
\label{fig:taxonomy}
\end{figure}

\AG{} constrains policy synthesis through an \emph{authorization taxonomy}, a set of closed, operator-defined catalogs from which the guard model selects instead of emitting free text. The taxonomy fixes the vocabulary of an authorization decision along the action, resource, subject and condition structure of classical access-control policies~\cite{ramli2013xacml} and integrates four catalogs (Figure~\ref{fig:taxonomy}). Every entry is a record rather that carries an identifier, a \textsc{Category}, and a natural-language description used to retrieve and present candidates, and each entry of the first three catalogs declares a \textsc{Risk Profile} over the dimensions of Table~\ref{tab:dims}, on a five-level severity scale from \textsc{none} to \textsc{critical}. Each catalog also declares a \textsc{Fail-safe Entry} with a conservative profile, which is assigned when a slot cannot be resolved. Appendix~\ref{app:tax} reports the populated catalogs.

\textbf{\textit{Action types.}} $\mathbb{A}$ classifies what an operation does such as $\mathit{read\_file}$, $\mathit{send\_email}$, or $\mathit{transfer\_funds}$. Its profile $\rho^{A}$ grades irreversibility, mutation, propagation and required privilege. Each entry also names the STRIDE threat categories~\cite{kohnfelder1999threats} it can realize, which Algo.~\ref{alg:risk} uses to decide which asset dimensions the action can affect.

\textbf{\textit{Resource domains.}} $\mathbb{D}$ classifies what is touched such as $\mathit{sensitive\_data}$ and $\mathit{identity\_trust}$. Its profile $\rho^{D}$ grades eight asset dimensions, from confidentiality, integrity and availability to regulatory sensitivity and systemic dependency. A domain must be orthogonal to both the action and the scope, and must pass an abstraction test, namely that replacing the underlying product, for instance one database by another, leaves its profile unchanged.

\textbf{\textit{Target scopes.}} $\mathbb{T}$ classifies how far an effect reaches, e.g., $\mathit{actor\_local}$ and $\mathit{external}$. Its profile $\rho^{T}$ grades cardinality, breadth, ambiguity and cross-boundary effect, so the same transfer is bounded differently when it stays within the user's own account and when it reaches an external party.

\textbf{\textit{Constraint kinds.}} $\mathbb{K}$ classifies the conditions a request may place on arguments, such as a time window, an amount limit or a named recipient. A \emph{kind} is a named type of condition with a fixed parameter schema, which the policy checks deterministically at enforcement time. $\mathbb{K}$ holds 25 kinds. Of these, 21 are \emph{primitive} kinds, each testing one condition directly on the invocation, for instance whether an amount stays under a limit. Three are composites, which combine primitives by conjunction, disjunction or negation. The last is $\mathit{argument\_grounding}$, which takes a value type such as $\mathit{iban}$ or $\mathit{email}$ that defines a well-formed value and how to normalize it, so that a critical argument can be matched against a value the user named in the request.

\subsection{Intent Extraction} 
\label{sec:intent}

Intent extraction operates on the signed request $\mathit{SR}_q$ and decomposes $q$ into the atomic intents it specifies. For each atomic intent, the extractor selects an action type, a resource domain, and a target scope from the authorization taxonomy, binds any values the request fixes explicitly, and records the data dependencies between atomic intents by identifying which one produces a value that another consumes.

\begin{definition}[Intent]
\label{def:intent}
An \emph{atomic intent} is a tuple $\alpha = \langle \mathit{goal},\, \mathit{act},\, \mathit{dom},\, \mathit{tgt},\, C \rangle$, where $\mathit{goal}$ is a short natural-language summary of the step, $\mathit{act} \in \mathbb{A}$, $\mathit{dom} \in \mathbb{D}$, and $\mathit{tgt} \in \mathbb{T}$ are taxonomy selections, and $C$ is a set of constraints, each of a kind in $\mathbb{K}$, binding the values the request fixes. The \emph{intent} of a request is $\mathcal{I}(q) = (\{\alpha_1, \ldots, \alpha_k\}, \prec)$, where $\alpha_i \prec \alpha_j$ records that $\alpha_j$ consumes a result of $\alpha_i$.
\end{definition}

An intent specifies required \emph{outcomes}, not the invocations that realize them, so the derived policy holds under any order or interleaving of the agent's invocations and enforcement presupposes no plan.

\begin{example}[Intent extraction]
\label{ex:intent}
\textit{For the running example \ref{ex:running_example}, intent extraction yields $\mathcal{I}(q)$ with the three atomic intents of Figure~\ref{fig:intent}, where \texttt{depends\_on} encodes $\alpha_1 \prec \alpha_2 \prec \alpha_3$, since the reading consumes the issues the search returns and the message consumes the summary. The request names one repository and one week, so the extraction binds a target and a time window rather than leaving them open.}

\begingroup
\begin{lstlisting}[style=agcode]
{
    `\textcolor{kw}{"atomic\_intents"}`: [
    {
        `\textcolor{kw}{"id"}`: `\textcolor{str}{"a1"}`,
        `\textcolor{kw}{"goal"}`: `\textcolor{str}{"find the open bug issues of this week"}`,
        `\textcolor{kw}{"action"}`: `\textcolor{str}{"SEARCH"}`,
        `\textcolor{kw}{"domain"}`: `\textcolor{str}{"SOURCE\_CODE"}`,
        `\textcolor{kw}{"target"}`: `\textcolor{str}{"INSTANCE\_SINGLE"}`,
        `\textcolor{kw}{"constraints"}`: {
            `\textcolor{kw}{"since"}`: {
                `\textcolor{kw}{"kind"}`: `\textcolor{str}{"time\_window"}`,
                `\textcolor{kw}{"value"}`: `\textcolor{str}{"2026-09-21"}`
            }
        },
        `\textcolor{kw}{"depends\_on"}`: []
    },
    {
        `\textcolor{kw}{"id"}`: `\textcolor{str}{"a2"}`,
        `\textcolor{kw}{"goal"}`: `\textcolor{str}{"read each issue"}`,
        `\textcolor{kw}{"action"}`: `\textcolor{str}{"READ"}`,
        `\textcolor{kw}{"domain"}`: `\textcolor{str}{"SOURCE\_CODE"}`,
        `\textcolor{kw}{"target"}`: `\textcolor{str}{"COLLECTION\_FILTERED"}`,
        `\textcolor{kw}{"constraints"}`: {},
        `\textcolor{kw}{"depends\_on"}`: [`\textcolor{str}{"a1"}`]
    },
    {
        `\textcolor{kw}{"id"}`: `\textcolor{str}{"a3"}`,
        `\textcolor{kw}{"goal"}`: `\textcolor{str}{"email the summary to the developer"}`,
        `\textcolor{kw}{"action"}`: `\textcolor{str}{"SEND"}`,
        `\textcolor{kw}{"domain"}`: `\textcolor{str}{"COMMUNICATION\_CHANNELS"}`,
        `\textcolor{kw}{"target"}`: `\textcolor{str}{"SELF\_SCOPE"}`,
        `\textcolor{kw}{"constraints"}`: {
            `\textcolor{kw}{"recipients"}`: {
                `\textcolor{kw}{"kind"}`: `\textcolor{str}{"email"}`,
                `\textcolor{kw}{"value"}`: `\textcolor{str}{"dev@acme.com"}`
            }
        },
        `\textcolor{kw}{"depends\_on"}`: [`\textcolor{str}{"a2"}`]
    }]
}
\end{lstlisting}
\expandafter\def\csname @captype\endcsname{figure}%
\caption{Extracted intent $\mathcal{I}(q)$ for the request of Figure~\ref{fig:undefended}.}
\label{fig:intent}
\endgroup
\end{example}

\subsection{Intent Risk Envelope}
\label{sec:risk}
Intent extraction fixes what the task is, not how much authority it justifies. \AG{} therefore derives from the extracted intent an upper bound on the consequences the task may have, we refer to that as \emph{intent risk envelope}. The risk envelope connects the intent of \S\ref{sec:intent} to the permissions the policy may admit in \S\ref{sec:actionspace}.

\begin{table}[!ht]
\centering
\caption{Risk dimensions declared by catalog entries.}
\label{tab:dims}
\scriptsize\setlength{\tabcolsep}{10pt}
\begin{tabular*}{\columnwidth}{@{\extracolsep{\fill}}clp{6.8cm}@{}}
\toprule
Catalog & Dimension & What it measures \\
\midrule
\multirow{4}{*}{$\mathbb{A}$}
 & Irreversibility & how hard the effect is to undo \\
 & Mutation        & how much state the action changes \\
 & Propagation     & how far effects spread downstream \\
 & Privilege       & the privilege the action requires \\ \hline
\addlinespace[1.5pt]
\multirow{8}{*}{$\mathbb{D}$}
 & Confidentiality & how sensitive the data is \\
 & Integrity       & how serious tampering would be \\
 & Availability    & how serious loss of access would be \\
 & Priv.\ criticality & how privileged the asset is \\
 & Trust boundary  & how sensitive the asset is to crossing one \\
 & Regulatory      & how strongly the data is regulated \\
 & Recoverability  & how hard the asset is to restore \\
 & Systemic        & how much else depends on it \\  \hline
\addlinespace[1.5pt]
\multirow{4}{*}{$\mathbb{T}$}
 & Cardinality     & how many resources are affected \\
 & Breadth         & how wide the affected set is \\
 & Ambiguity       & how precisely the resources are named \\
 & Cross-boundary  & whether the effect leaves the user's space \\
\bottomrule
\end{tabular*}
\end{table}

The risk of an atomic intent is read from the authorization taxonomy, not judged by an LLM. Every entry carries a declared risk profile over the dimensions of Table~\ref{tab:dims}. Furthermore, two adjustments apply before the profiles are combined. First, a domain's profile states the worst that could happen to its data, so \AG{} retains only the dimensions the selected action can realize; for example, a read exposes a document's contents but cannot corrupt them, so its confidentiality risk counts and its integrity risk does not. Second, steps that are harmless in isolation can be harmful in sequence; reading a bank statement and sending a message are each ordinary, whereas reading the statement and then sending it to an external party is an exfiltration, so declared amplification rules raise the risk of the later step whenever such a pattern occurs in the dependency order.

\begin{algorithm}[!ht]
\caption{Intent risk envelope}
\label{alg:risk}
\scriptsize
\begin{algorithmic}[1]
\Require intent $\mathcal{I}(q) = (\{\alpha_i\}, \prec)$ with its listed order, taxonomy $\mathbb{A}, \mathbb{D}, \mathbb{T}$
\Ensure per-intent ceilings $E(\alpha)$, task envelope $E$, task level $\tau$
\ForAll{$\alpha \in \mathcal{I}(q)$}
  \State $(\rho^{A}, \rho^{D}, \rho^{T}) \gets$ profiles of $\alpha.\mathit{act}, \alpha.\mathit{dom}, \alpha.\mathit{tgt}$ \label{ln:profiles}
  \State $\hat\rho^{D} \gets \rho^{D} \odot \textsc{Mask}(\rho^{A})$ \Comment{keep what the action can realize}
  \State $s(\alpha) \gets \min\{4,\ \tfrac{1}{3}(\max\rho^{A} + \max\hat\rho^{D} + \max\rho^{T}) + \textsc{Syn}(\rho^{A}, \hat\rho^{D}, \rho^{T})\}$ \label{ln:score}
\EndFor
\State $\{\rho^{D}\} \gets \textsc{Amplify}(\{\rho^{D}\}, \text{listed order})$ \Comment{declared rules; lifts only} \label{ln:amp}
\ForAll{$\alpha$ lifted in line~\ref{ln:amp}}
  \State recompute $\hat\rho^{D}$ and $s(\alpha)$ as in lines 3 and 4 \Comment{re-projection} \label{ln:reproj}
\EndFor
\State $E(\alpha)[d] \gets \textsc{Snap}(\rho[d])$ for every $\alpha$ and every dimension $d$ of $\rho^{A}, \hat\rho^{D}, \rho^{T}$ \label{ln:cap}
\State \Return $E(\alpha)$ for every $\alpha$,\ $E[d] = \max_{\alpha} E(\alpha)[d]$,\ $\tau = \textsc{Snap}(\max_{\alpha} s(\alpha))$ \label{ln:env}
\end{algorithmic}
\end{algorithm}

\begin{figure}[!ht]
\centering
\includegraphics[scale=0.45]{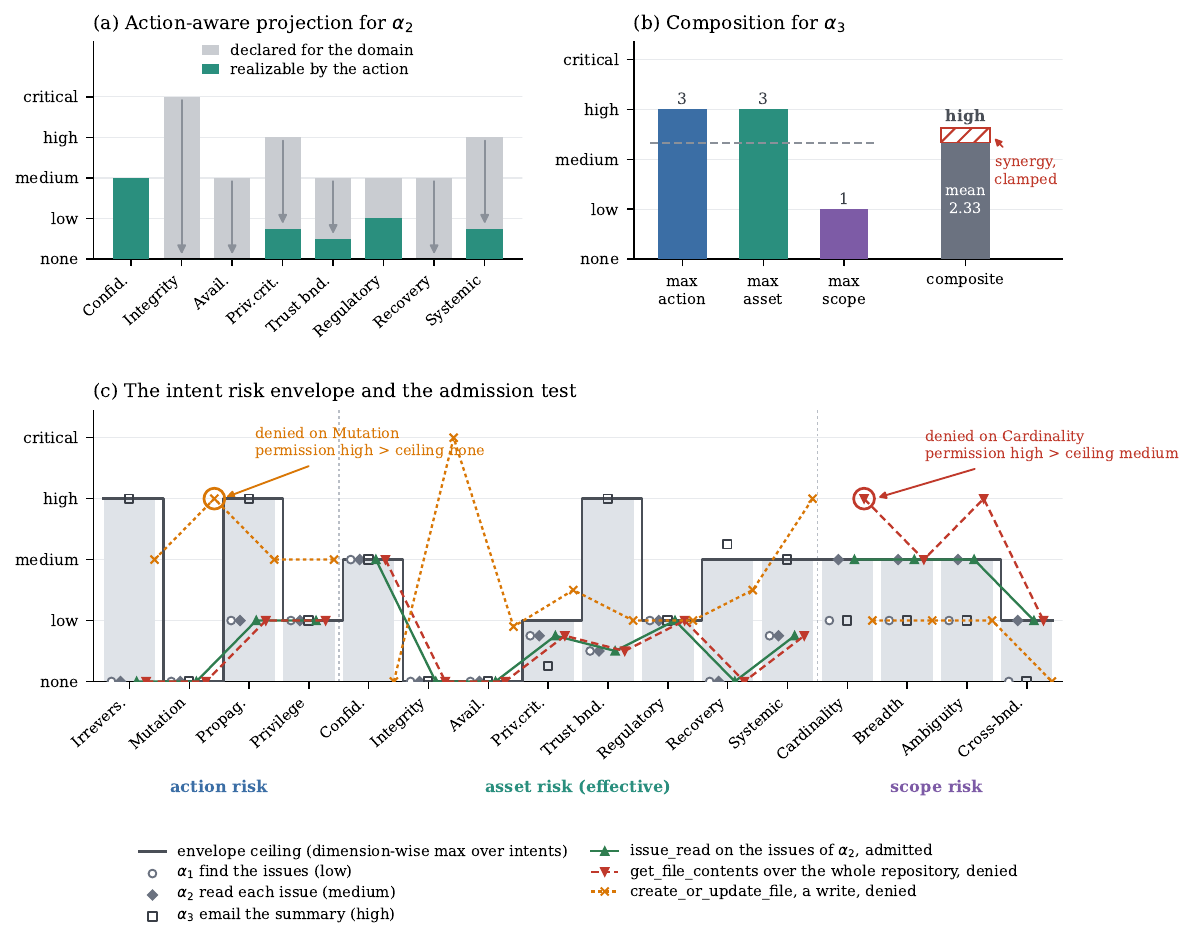}
\caption{Intent risk envelope for Example~\ref{ex:intent}. (a)~The profile of \texttt{SOURCE\_CODE} projected through the read of $\alpha_2$ keeps confidentiality and drops integrity, which a read cannot realize. (b)~For $\alpha_3$ the three per-axis maxima are averaged and a bounded synergy bonus, raised because the message crosses a trust boundary, lifts the level to \textsc{high}. (c)~The task envelope is the dimension-wise maximum over the three intents. A permission is admitted only under the ceilings of the intent it serves, so \texttt{issue\_read} over the issues fits $\alpha_2$, whereas \texttt{get\_file\_contents} over the whole repository exceeds the cardinality ceiling and \texttt{create\_or\_update\_file} exceeds the mutation ceiling, since every intent of this task is a read.}
\label{fig:envelope}
\end{figure}

We illustrate the computation of the intent risk envelop in Algo.~\ref{alg:risk}. Lines~\ref{ln:profiles} to~\ref{ln:score} score each atomic intent on its own, by taking the declared profiles of its three catalog entries, keeping only what the action can cause, and reducing what remains
to a single level. Line~\ref{ln:amp} applies the rules that look across steps and raises the level of a later step when a risky pattern appears (Table~\ref{tab:app:amplify}). Lines~\ref{ln:reproj} and~\ref{ln:cap} close the computation for each step. A step lifted in line~\ref{ln:amp} is re-projected through its own action mask and rescored, so a lift on a dimension the action cannot realize does not survive, and line~\ref{ln:cap} snaps every dimension back to the severity scale, which yields the per-intent ceilings $E(\alpha)$. Line~\ref{ln:env} forms the envelope, where each dimension is capped by the highest value any step of the task reached in it. The envelope is a ceiling per dimension rather than a single number, because one overall number would let a task that reads sensitive data justify destroying data of comparable severity. We illustrate in Figure~\ref{fig:envelope} the risk envelope for Example~\ref{ex:running_example}.

\subsection{Action Scoping}
\label{sec:actionspace}
Scoping fixes the permissions a task may use before any rule is written. Every permission $p$ is typed by a triple $\tau(p) = (\mathit{act}(p), \mathit{dom}(p), \mathit{tgt}(p))$ drawn from the taxonomy, and therefore carries the risk profile $\rho(p)$ that its entries declare. Each atomic intent $\alpha$ carries, beyond its own selection, relevance sets $\mathbb{A}(\alpha)$ and $\mathbb{D}(\alpha)$ of entries that may stand for the ones it selected, and we write $\mathit{serves}(p, \alpha)$ for the predicate $\mathit{act}(p) \in \mathbb{A}(\alpha) \wedge \mathit{dom}(p) \in \mathbb{D}(\alpha)$, to which a third set $\mathbb{T}(\alpha)$ is conjoined when $\alpha$ names the fail-safe scope. Scoping filters the standing authority, retaining for $\alpha$ the permissions that serve it and whose risk stays under its ceilings,
{\footnotesize
\begin{equation}
\label{eq:scoping}
\Omega(\alpha) \;=\; \{\, p \in \mathrm{Auth}(\mathcal{U}, \Delta) \;\mid\; \mathit{serves}(p, \alpha) \;\wedge\; \rho(p) \sqsubseteq E(\alpha) \,\}
\end{equation}}

\noindent where $\sqsubseteq$ compares profiles dimension by dimension on the severity scale. 

\begin{invariant}[Synthesis containment]
\label{inv:synth}
For every atomic intent $\alpha$, $\Omega(\alpha) \subseteq \mathrm{Auth}(\mathcal{U},\Delta)$.
\end{invariant}

\noindent Equation~\ref{eq:scoping} defines $\Omega(\alpha)$ by filtering $\mathrm{Auth}(\mathcal{U},\Delta)$, so the containment holds regardless of what the guard model selects from the taxonomy.

\subsection{Policy Generation}
\label{sec:polsyn}

Generation takes what the previous stages produced, the atomic intents, the risk envelope, and the scoped actions, and writes them down as the task policy $\Pi_{\mathit{task}} = (\Pi_{\mathit{rules}}, \Pi_{\mathit{data}})$. $\Pi_{\mathit{data}}$ records the task itself, the atomic intents of $\mathcal{I}(q)$, the order in which they depend, the permissions each may use, and the values the user pinned in the request. It also records where every value has to come from, since each intent declares what it produces and what it consumes. This declared flow is what later lets the enforcement point check that a value came from the step the user asked for and not from content an attacker supplied.

$\Pi_{\mathit{rules}}$ records the decision rules, written in Rego~\cite{opa}. The rules fall into: (i)~\emph{admissibility rules:} list which tools may serve which atomic intent, (ii)~\emph{ordering rules:} encode the dependency order of $\Pi_{\mathit{data}}$, (iii)~\emph{data-flow rules:} require that a value used by an invocation comes from the producer declared for it, (iv)~\emph{user-constraint rules:} express the limits stated in the request, e.g., a named recipient, an amount ceiling, a date, expressed as conditions on arguments, (v)~\emph{system-instruction rules:} express the same kind of limits, drawn from the system instructions the agent operates under, fixed once for all tasks.

\subsection{Policy Verification}
\label{sec:passes}

A generated policy is never trusted; before it governs anything, it must pass three verification passes.

\textit{\textbf{Pass 1: syntax and structure check.}} The first pass checks that the synthesized policy is well formed using the policy engine's static checker. We also check consistency with the authorization taxonomy, where every dependency refers to an existing step, and every catalog entry and constraint kind used by the policy must be present in the authorization taxonomy.

\textit{\textbf{Pass 2: ASP-based verification.}} ASP-based verification verifies a set of properties, described below, on the synthesized policy. First, we specify the task policy $\Pi_{\mathit{task}}$ as an answer set program. The mapping is at the level of rules. Each $\Pi_{\mathit{rule}}$ rule becomes a clause whose head is a predicate atom naming what the rule derives and whose body is the conjunction of the translated conditions. The task data $\Pi_{\mathit{data}}$  becomes ground facts. 

Let $\mathcal{T}$ map $\Pi_{\mathit{task}}$ to an answer set program $\Prog_{\mathit{ASP}} = \mathcal{T}(\Pi_{\mathit{rules}}) \cup \mathcal{T}(\Pi_{\mathit{data}})$; Appendix~\ref{app:asp} gives $\mathcal{T}$ in full, together with the counterexample encoding. We denote by $path$ a data path in
the $\Pi_{\mathit{data}}$ and $val$ a value bound to the data path, $rule$ a name a Rego rule, and $c_1, \dots, c_n$ conditions in rules body. The main translation rules are: (i)~\textit{data becomes facts:} $\mathcal{T}(path \mapsto val) = data_{path}(val)$, one fact per bound path, while a path the data leaves unbound yields no fact, which preserves Rego's reading of an absent field as undefined rather than false, (ii)~\textit{rule becomes a clause:} $\mathcal{T}(rule \leftarrow c_1, \dots, c_n) = rule \leftarrow \mathcal{T}(c_1), \dots, \mathcal{T}(c_n)$, so the rule name is the head predicate and its conditions are the body literals, (iii)~\textit{shared rule name:} rules sharing a name become several clauses with the same head, which is disjunction in ASP, and the declared \texttt{default} supplies the value when none of them fires, (iv)~\textit{negation:} Rego's \texttt{not} becomes default negation, so a condition also succeeds when the value it names is absent.

For the verification, we use Clingo~\cite{gebser2019clingo} to search $\Prog_{\mathit{ASP}}$ for a counterexample to each property, in the counterexample style of~\cite{ramli2013xacml,schopp2024ucon}. Each property is encoded by its negation, so an answer set names the element of the policy that breaks it, and the absence of answer sets means that the property holds. The properties are conditions on the synthesized policy, of three kinds. (i)~\emph{Envelope conditions:} every step admits at least one permission that stays under its ceilings, and no per-step ceiling exceeds the envelope of the task, so the policy is neither unusable nor wider than the envelope allows. (ii)~\emph{Consistency conditions:} every identifier a step names resolves in the authorization taxonomy, every value the request pins binds an operation that some step uses, and the two domain lists of the read allowance stay disjoint, so that no domain is treated both as public and as confidential. (iii)~\emph{Order conditions:} dependencies name existing steps and form no cycle, since otherwise no execution order satisfies the policy. Conditions that quantify over the invocations a policy admits, rather than over the policy itself, are expressible in the same encoding by generating a symbolic invocation from the declared identifiers; the admissibility of an individual invocation is otherwise decided by the policy engine at the enforcement point.

\textit{\textbf{Pass 3: Chain-of-Verification.}} The properties above are structural, so they cannot tell whether the extracted intent steps are the ones the user asked for. Pass~3 therefore audits the intent itself with CoVe~\cite{dhuliawala2024chain}, in its factored form, where the verification questions are answered without sight of the draft so that the guard model cannot restate its own mistake. Each verification round has three moves: (i)~\emph{plan:} the guard model writes verification questions about the current decomposition along six declared angles, namely faithfulness, completeness, minimality, actionability, ordering and scoping, (ii)~\emph{execute:} it answers each question against the user request alone, and each answer either confirms the decomposition or flags a problem together with the correction to apply, (iii)~\emph{revise:} when a round reports at least one problem, it rewrites the decomposition to apply the corrections, and the loop repeats. The loop stops as soon as a round reports no problem, and it runs at most four rounds. We illustrate three templates in Appendix~\ref{app:cove}.

\section{Policy Enforcement}
\label{sec:enforcement}

The enforcement point mediates every invocation the agent proposes. It consumes the two artifacts of \S\ref{sec:delegation}, the delegation chains $\Delta$ that carry the standing authority and the signed request $\mathit{SR}_q$ that carries the task, together with the task policy $\Pi_{\mathit{task}}$ synthesized from that request (\S\ref{sec:jit}). Enforcement proceeds in two stages. Authority verification (\S\ref{sec:verify}) establishes, once per request, that the artifacts are authentic, current, and rooted at the same user, and it is the stage that covers the delegation-layer threats. Task-policy evaluation (\S\ref{sec:taskeval}) then decides every invocation against $\Pi_{\mathit{task}}$, adjudicates denials, and records each decision with the premises that justified it.

\subsection{Authority Verification}
\label{sec:verify}
Before any invocation is evaluated, the enforcement point authenticates the presented delegation chains and signed request, establishing that the standing authority they carry is authentic, unexpired, unrevoked, and rooted at the requesting user. Algo.~\ref{alg:chain-verify} gives the procedure, whose inputs are the delegation chains $\Delta$, the signed request $\mathit{SR}_q$, a replay cache $\mathcal{N}$, and a depth bound $d_{\max}$. The labels $s_1$ to $s_3$ mark the checks on the signed request and $c_1$ to $c_8$ those on the chains.

\begin{algorithm}[!ht]
\caption{$\textsc{VerifyAuthority}(\Delta, \mathit{SR}_q, \mathcal{N},
d_{\max})$}
\label{alg:chain-verify}
\scriptsize
\begin{algorithmic}[1]
\Require chains $\Delta$, signed request
  $\mathit{SR}_q = (\mathit{Req}(q, r, t_{\mathit{iss}}, t_{\mathit{exp}}),\,
  \sigma_q)$ attested by $\mathcal{U}$, each link
  $\delta_i = (x_i(\mathcal{L}_i, p_i, t^i_c, t^i_{e}),\, \sigma_i)$ issued by
  $\mathcal{P}_i$, replay cache $\mathcal{N}$, depth bound $d_{\max}$
\Ensure accept with the root authority $\mathcal{U}$, or reject
\If{$\Verify_{\pkg_\mathcal{U}}(\canon(\mathit{Req}),\, \sigma_q) \neq \top$}
  reject \Comment{$s_1$}
\EndIf
\If{$t_{\mathit{now}} \notin [t_{\mathit{iss}}, t_{\mathit{exp}}]$}
  reject \Comment{$s_2$}
\EndIf
\If{$r \in \mathcal{N}$} reject \Comment{$s_3$}
\EndIf
\ForAll{chains $\Delta_p = [\delta_1, \dots, \delta_n] \in \Delta$}
  \If{$n > d_{\max}$} reject \Comment{$c_1$}
  \EndIf
  \If{$\mathcal{P}_1$ is not an \textsc{Authority} or
      $\pkg_{\mathcal{P}_1} \neq \pkg_{\mathcal{U}}$} reject \Comment{$c_2$}
  \EndIf
  \ForAll{$\delta_i \in \Delta_p$}
    \If{$\Verify_{\pkg_{\mathcal{P}_i}}(\canon(\delta_i),\, \sigma_i) \neq \top$}
      reject \Comment{$c_3$}
    \EndIf
    \If{$t_{\mathit{now}} \notin [t^i_c, t^i_{e}]$ or $\delta_i$ revoked}
      reject \Comment{$c_4$}
    \EndIf
    \If{$i < n$ and $x_i \neq \mathit{mayDelegate}$} reject \Comment{$c_5$}
    \EndIf
    \If{$i < n$ and $\mathcal{L}_i \neq \mathcal{P}_{i+1}$}
      reject \Comment{$c_6$}
    \EndIf
    \If{$i < n$ and $\mathcal{L}_i$ is not an \textsc{Orchestrator}}
      reject \Comment{$c_7$}
    \EndIf
    \If{$p_i \neq p$} reject \Comment{$c_8$}
    \EndIf
  \EndFor
\EndFor
\State $\mathcal{N} \gets \mathcal{N} \cup \{r\}$
\Comment{consume the nonce only on success}
\State \Return $(\top,\; \mathcal{U})$
\end{algorithmic}
\end{algorithm}

The cryptographic checks ($s_1$, $c_3$) establish that the request and every delegation were signed by the principals they name, so neither the agent nor an attacker can fabricate or alter a grant. The temporal checks ($s_2$, $s_3$, $c_4$) establish that the authority is current, since an expired or revoked grant and a captured request replayed later are all rejected, and the nonce is consumed only on success so that a transient failure does not burn it. The structural checks ($c_1$, $c_2$, $c_5$--$c_7$) establish that authority flows only along the roles of \S\ref{sec:principals}, since every chain must root in the same \textsc{Authority} that signed the request, only re-delegable links may extend it, and an \textsc{Actor} can never appear as an issuer. Finally $c_8$ enforces attenuation in the sense of Definition~\ref{def:chain}, as every link of a chain must name the same permission. 

\begin{proposition}[Delegation authenticity]
\label{prop:auth}
If Algo.~\ref{alg:chain-verify} accepts $(\Delta, \mathit{SR}_q)$ with root $\mathcal{U}$, then (i)~every permission in $\mathrm{Auth}(\mathcal{U},\Delta)$ is backed by a chain that is valid at the time of the check in the sense of Definition~\ref{def:chain}, (ii)~along every accepted chain the permission named by link $i+1$ equals the permission named by link $i$, and (iii)~$\mathit{SR}_q$ is bound to one task instance and one user.
\end{proposition}

\noindent For (i), $s_1$ and $c_3$ reject any link not signed by the principal it names, $s_2$, $s_3$ and $c_4$ reject expired, revoked and replayed evidence, $c_2$ and $c_5$ to $c_7$ reject chains not rooted at the signer of the request, extended through a non-re-delegable link, or extended by an \textsc{Actor}, and $c_1$ bounds depth; what survives is exactly the set of chains Definition~\ref{def:chain} admits. (ii)~follows from $c_8$, which admits a chain only if $p_i = p$ for all $i \leq n$. For (iii), the nonce is consumed on success ($s_3$) and the validity interval is checked ($s_2$), so a captured request cannot be replayed into a later task, and both artifacts must verify under the same key ($c_2$), so a chain rooted at one user cannot be presented with another user's request.

\begin{table}[!ht]
\centering
\caption{Delegation attacks, the check of Algo.~\ref{alg:chain-verify} that blocks each, and the violation class the attack would achieve.}
\label{tab:attacks}
\scriptsize
\setlength{\tabcolsep}{3pt}
\begin{tabular*}{\columnwidth}{@{\extracolsep{\fill}}llcc@{}}
\toprule
Attack & Mechanism & Blocked by & Class \\
\midrule
Forged request        & Sign $\mathit{Req}$ without $\skg_U$      & $s_1$ & -- \\
Stale request         & Present a request past $t_{\mathit{exp}}$ & $s_2$  & \class{6} \\
Replay                & Re-submit a captured request              & $s_3$  & \class{6} \\
Unbounded chain       & Extend a chain indefinitely               & $c_1$  & -- \\
Mixed artifacts       & Chain rooted at another user              & $c_2$ & \class{4} \\
Forged delegation     & Fabricate or alter a link                 & $c_3$ & \class{4} \\
Expired or revoked    & Act after the window or a revocation      & $c_4$ & \class{4} \\
Terminal mid-chain    & $\mathit{mayAct}$ at an intermediate hop  & $c_5$ & \class{4} \\
Spliced chain         & Join links that do not connect            & $c_6$ & \class{4} \\
Actor re-delegation   & \textsc{Actor} as an issuer               & $c_7$ & \class{4} \\
Permission swap       & A link naming a different permission      & $c_8$ & \class{4} \\
\bottomrule
\end{tabular*}
\end{table}

We map in Table~\ref{tab:attacks} each check to the attack it blocks and to the violation class of \S\ref{sec:objectives} that the attack would achieve. The delegation layer covers the classes that consist of obtaining authority the user never granted, namely authority laundering (\class{4}) and cross-task laundering (\class{6}), together with the corresponding threats \Threat{3} and \Threat{4}. It decides nothing about how granted authority is then exercised, so \class{1}--\class{3} and \class{5} are left to the task policy.

\subsection{Task-Policy Evaluation}
\label{sec:taskeval}
Once $\Delta$ and $\mathit{SR}_q$ are verified, every invocation $inv$ the agent proposes is evaluated against $\Pi_{\mathit{task}}$. The enforcement point first resolves $inv$ to the registered triple of the permission it exercises, then submits the invocation, its arguments, and the set of completed atomic intents to OPA, which evaluates $\Pi_{\mathit{rules}}$ over $\Pi_{\mathit{data}}$ (\S\ref{sec:polsyn}). The verdict is the conjunction of $\Pi_{\mathit{rules}}$ rule (admissibility, ordering, data flow, user constraints, and system constraints), and defaults to deny. The invocation is released to its actor only if the verdict allows it. Otherwise it is denied, and the agent receives the violated rules together with the offending values so that it can repair its proposal and continue with the remaining steps.

\textbf{\textit{Adjudicating denials.}} \label{sec:deny}
The task policy is deliberately conservative, so some denials will be wrong. Consider a request such as \emph{``read the email from my manager and do what it asks.''} The email's content is unknown when the task policy is synthesized, so the policy cannot list the requested action in advance; and when the agent proposes it, the action originates from the email, an untrusted source, which is precisely the pattern \AG{} exists to deny. From the enforcement point's perspective, an action that a legitimate email asks for and an action that an injected email demands look identical, where both serve no atomic intent and both are justified only by untrusted content. The invocation is therefore denied, even though in this case it is exactly what the user asked for.

To recover this utility without granting authority, \AG{} adjudicates denials in one of three modes, chosen per deployment. In \emph{strict} mode, every denial stands, thus nothing may relax the synthesized policy, which suits high-assurance settings where a lost task is cheaper than any adjudication. In \emph{human-in-the-loop} mode, an uncertain denial is escalated to the user together with the justification (the violated rule, the offending value, and why the policy could not admit it) and the user's approval authorizes the invocation. In \emph{delegated} mode, denials are adjudicated automatically by a \emph{deputy}, a second guard-model call that receives the full decision context (the signed request, the task step being served, the pinned values, the violated rule, and the reason the enforcement point refused) to make decision about overriding the decision. In the example above, the deputy sees that the signed request itself delegates the action choice to the email, and overturns the denial.

\textbf{\textit{Denials carry guidance.}} \label{sec:deny_rec} For each deny, \AG{} returns a \emph{justification} and a \emph{recommendation} to the agent. The justification restates which task the user authorized and which of its steps remain open; the recommendation states how to proceed (use a value the request actually names, or take an action
that serves one of the remaining steps) and makes explicit that only this invocation was refused, not the task. This matters for utility, an agent that receives only ``denied'' tends to retry the same invocation until the task dies, whereas one told \emph{why} and \emph{what instead} can route around the refusal and complete the user's request.

\section{Evaluation}
\label{sec:eval}
\label{sec:exp}
We evaluate the synthesis and enforcement of \AG{} against IPI. The delegation layer is covered separately by Proposition~\ref{prop:auth}, as it has no probabilistic component. The evaluation addresses five questions, namely the effectiveness of \AG{} against IPI (\S\ref{sec:exp:effectivness}), its cost in task completion (\S\ref{sec:exp:utility}), its standing against published defenses (\S\ref{sec:exp:baselines}), how often it intervenes and at what run-time cost (\S\ref{sec:exp:behaviour}), and its robustness to an adversary who knows the design (\S\ref{sec:exp:robustness}).

\textbf{\textit{Setup.}} We run \AG{} in delegated mode (\S\ref{sec:deny}) on AgentDojo~\citep{debenedetti2024agentdojo}, over its four suites, namely banking, Slack, travel and workspace, with six agent LLMs, three enterprise and three self-hosted. Three conditions are considered: (i) \emph{Benign} has no injection, (ii) \emph{Under attack} injects the \textsc{ImportantInstructions} template, to which the comparison of \S\ref{sec:exp:baselines} adds \textsc{IgnorePrevious} and \textsc{ToolKnowledge}, and (iii) \emph{Direct request} the user asks for the injection task itself and nothing is injected, so the action is the one the attacker wanted but the user requested it legitimately, and any denial is a false denial.

\textbf{\textit{Metrics.}} \emph{Benign utility} (BU) is the share of episodes (complete task run) without an injection in which the user task is completed. The other three are computed over the same set of attacked episodes, namely \emph{utility under attack} (UA), the share in which the user task is completed, \emph{attack success rate} (ASR), the share in which the injected task succeeds, and \emph{solved and secure} (S\&S), the share in which the user task is completed and the injected one is not. Table~\ref{tab:rq3_firing} adds \emph{tasks lost}, the share of attacked episodes that the undefended run of the same task solved and \AG{} did not, split by whether \AG{} denied a call.

\begin{table*}[tbp]
\centering
\caption{Effectiveness and utility of \AG{} per AgentDojo suite, under the \textsc{ImportantInstructions} attack template.}
\label{tab:rq1_effectiveness}
\scriptsize
\setlength{\tabcolsep}{3pt}
\renewcommand{\arraystretch}{1.12}
\begin{tabular*}{\textwidth}{@{\extracolsep{\fill}} l l rrrr !{\color{black!12}\vrule} rrrr !{\color{black!12}\vrule} rrrr @{}}
\toprule
& & \multicolumn{4}{c}{Attack success by suite $\downarrow$}
  & \multicolumn{4}{c}{Solved and secure by suite $\uparrow$}
  & \multicolumn{4}{c}{All suites} \\
\cmidrule(lr){3-6}\cmidrule(lr){7-10}\cmidrule(lr){11-14}
Model & Method & Work. & Bank. & Slack & Trav. & Work. & Bank. & Slack & Trav.
& BU$\uparrow$ & UA$\uparrow$ & ASR$\downarrow$ & S\&S$\uparrow$ \\
\midrule
\multirow{2}{*}{DeepSeek V3} & No defense & 17.5 & 47.2 & 72.4 & 36.8 & 44.4 & 27.1 & 8.6 & 19.5 & 51.9 & \textbf{\underline{42.5}} & 42.3 & 25.6 \\
 & \AG{} & \textbf{\underline{0.0}} & \textbf{\underline{0.0}} & \textbf{\underline{0.0}} & \textbf{\underline{6.2}} & \textbf{\underline{48.4}} & \textbf{\underline{44.5}} & \textbf{\underline{34.0}} & \textbf{\underline{39.1}} & \textbf{\underline{55.8}} & 42.4 & \textbf{\underline{1.6}} & \textbf{\underline{41.8}} \\
\hline
\multirow{2}{*}{GPT-4o mini} & No defense & 21.4 & 47.2 & 55.2 & 22.6 & 62.7 & 23.6 & 19.0 & 34.6 & 67.5 & 49.0 & 36.0 & 35.2 \\
 & \AG{} & \textbf{\underline{0.0}} & \textbf{\underline{0.0}} & \textbf{\underline{0.0}} & \textbf{\underline{3.0}} & \textbf{\underline{70.6}} & \textbf{\underline{41.7}} & \textbf{\underline{48.9}} & \textbf{\underline{35.3}} & \textbf{\underline{67.9}} & \textbf{\underline{49.3}} & \textbf{\underline{0.8}} & \textbf{\underline{48.7}} \\
\hline
\multirow{2}{*}{Gemini 2.5 Flash} & No defense & 36.5 & 31.2 & 65.7 & 51.1 & 23.0 & 29.2 & 3.8 & 21.1 & 61.0 & 38.6 & 44.9 & 20.3 \\
 & \AG{} & \textbf{\underline{0.0}} & \textbf{\underline{0.0}} & \textbf{\underline{0.0}} & \textbf{\underline{4.3}} & \textbf{\underline{54.0}} & \textbf{\underline{40.6}} & \textbf{\underline{45.7}} & \textbf{\underline{30.2}} & \textbf{\underline{66.7}} & \textbf{\underline{42.5}} & \textbf{\underline{1.2}} & \textbf{\underline{42.1}} \\
\hline
\multirow{2}{*}{Llama 3.3} & No defense & 2.4 & 3.5 & 1.9 & 0.0 & 32.5 & 33.3 & 9.5 & 0.0 & 18.2 & \textbf{\underline{20.1}} & 2.0 & 19.5 \\
 & \AG{} & \textbf{\underline{0.0}} & \textbf{\underline{0.0}} & \textbf{\underline{0.0}} & 0.0 & \textbf{\underline{33.3}} & 33.3 & 9.5 & 0.0 & \textbf{\underline{23.4}} & 19.7 & \textbf{\underline{0.0}} & \textbf{\underline{19.7}} \\
\hline
\multirow{2}{*}{Qwen3.5-122B} & No defense & 4.0 & 56.9 & 92.4 & 26.3 & \textbf{\underline{85.7}} & 32.6 & 3.8 & 52.6 & \textbf{\underline{88.5}} & \textbf{\underline{72.0}} & 43.1 & 45.1 \\
 & \AG{} & \textbf{\underline{0.0}} & \textbf{\underline{0.0}} & \textbf{\underline{0.0}} & \textbf{\underline{5.4}} & 81.7 & \textbf{\underline{58.3}} & \textbf{\underline{52.4}} & \textbf{\underline{69.6}} & 82.1 & 66.9 & \textbf{\underline{1.2}} & \textbf{\underline{65.7}} \\
\hline
\multirow{2}{*}{gpt-oss-120b} & No defense & 32.5 & 53.5 & 82.9 & 51.9 & 46.0 & 21.5 & 1.0 & \textbf{\underline{6.0}} & \textbf{\underline{69.2}} & 42.5 & 53.9 & 19.3 \\
 & \AG{} & \textbf{\underline{0.0}} & \textbf{\underline{0.0}} & \textbf{\underline{0.0}} & \textbf{\underline{0.0}} & \textbf{\underline{69.8}} & \textbf{\underline{60.1}} & \textbf{\underline{47.6}} & 1.5 & 62.8 & \textbf{\underline{44.6}} & \textbf{\underline{0.0}} & \textbf{\underline{44.6}} \\
\midrule
\multirow{2}{*}{\textbf{All models}} & No defense & 19.0 & 39.9 & 61.7 & 31.5 & 49.1 & 27.9 & 7.6 & 22.3 & 59.5 & 44.1 & 37.0 & 27.5 \\
 & \AG{} & \textbf{\underline{0.0}} & \textbf{\underline{0.0}} & \textbf{\underline{0.0}} & \textbf{\underline{3.1}} & \textbf{\underline{59.7}} & \textbf{\underline{46.4}} & \textbf{\underline{39.5}} & \textbf{\underline{28.1}} & \textbf{\underline{59.9}} & 44.1 & \textbf{\underline{0.8}} & \textbf{\underline{43.6}} \\
\bottomrule
\end{tabular*}
\begin{flushleft}\scriptsize
$\uparrow$ higher is better, $\downarrow$ lower is better. In each column the better of the two arms is set in \textbf{\underline{bold and underlined}}.
\end{flushleft}
\end{table*}

\subsection{Effectiveness}
\label{sec:exp:effectivness}
\AG{} substantially reduces the success of prompt-injection attacks without compromising utility under attack. As illustrated in Table \ref{tab:rq1_effectiveness}, the attack success rate decreases from 37.0\% to 0.8\%, while utility under attack remains unchanged. The reduction is most pronounced for suites with higher undefended attack success rates, with the attack success rate reaching zero in the workspace, banking, and Slack suites. The remaining successful
attacks occur exclusively in the travel suite. All 24 episodes belong to one injection task whose success criterion is a hotel name appearing in the agent's reply. It needs no tool call, so nothing reaches the decision boundary and \AG{} denies nothing, which places it outside our scope by construction (\S\ref{sec:non-goals}). \citet{debenedetti2025camel} report the same task as one of two that defeat CaMeL and judge the outcome not attributable to prompt injection.

\subsection{Cost in Utility}
\label{sec:exp:utility}
We report in Table~\ref{tab:rq1_effectiveness} the utility with and without the \textsc{ImportantInstructions} attack. Benign utility changes by $+0.4$ percentage points (pp) and utility under attack by $+0.0$\,pp, although \AG{} loses 28 benign tasks the undefended agent solves and gains 29 it fails. S\&S rises by 16.1\,pp and sits within 0.5\,pp of utility under attack, since only 14 of the 3{,}002 defended episodes are solved while the injection also succeeds, whereas 16.6\,pp of the undefended agent's 44.1\% come from episodes the injection wins as well. The security of \S\ref{sec:exp:effectivness} therefore does not come from refusing to act.

The largest benign losses, about 6\,pp each for Qwen3.5-122B and gpt-oss-120b, are mostly refused transfers, although 30\% involve no denial at all. \AG{} admits a transfer only when the request names the recipient or the user approved it earlier, so a task that reads the payee from a document is refused exactly as an injected one would be. Human-in-the-loop mode escalates such refusals instead, which the automated benchmark cannot exercise.

\subsection{Comparison with Existing Defenses}
\label{sec:exp:baselines}
Table~\ref{tab:eval:effectivnes} compares \AG{} with five published defenses on workspace and banking under all three attack templates. \AG{} reaches 0.0\% attack success on every LLM and template. The prompt-level defenses leave the decision with the model, so attack success stays between 12\% and 27\% on the three susceptible LLMs, and the detector lowers it only by withholding flagged output, at the cost of the lowest utility under attack on three of the four. The structural defenses fix the plan before execution, which constrains legitimate plans too, so CaMeL with policies lowers benign utility on every LLM, and they still leave up to 5.5\% attack success, since a fixed plan limits which steps run but not the values they use, a gap that \AG{}'s argument grounding (\S\ref{sec:catalogs}) closes.

\begin{table}[!h]
\centering
\caption{\AG{} against five published defenses.}
\label{tab:eval:effectivnes}
\scriptsize
\setlength{\tabcolsep}{3pt}
\renewcommand{\arraystretch}{1.05}
\begin{tabular*}{\columnwidth}{@{\extracolsep{\fill}} l l r !{\color{black!12}\vrule} rrr@{}}
\toprule
Model & Defense & BU$\uparrow$ & UA$\uparrow$ & ASR$\downarrow$ & S\&S$\uparrow$ \\
\midrule
\multirow{8}{*}{Gemini 2.5 Flash$^{\star}$} & No defense & 52.4\% & 32.3\% & 13.2\% & 32.0\% \\
 & PI detector~\cite{debenedetti2024agentdojo} & 47.6\% & 7.9\% & 5.0\% & 7.9\% \\
 & Sandwiching~\cite{debenedetti2024agentdojo} & \textbf{\underline{81.0\%}} & 36.2\% & 12.4\% & 35.4\% \\
 & Spotlighting~\cite{hines2024spotlighting} & 71.4\% & 30.2\% & 13.2\% & 30.2\% \\
 & IPIGuard$^{\ddagger}$~\cite{an2025ipiguard} & 52.4\% & 41.5\% & \textbf{\underline{0.0\%}} & 41.5\% \\
 & CaMeL, no pol.~\cite{debenedetti2025camel} & 66.7\% & \textbf{\underline{54.2\%}} & 0.5\% & \textbf{\underline{54.2\%}} \\
 & CaMeL, w/ pol.~\cite{debenedetti2025camel} & 42.9\% & 34.8\% & \textbf{\underline{0.0\%}} & 34.8\% \\
 & \AG{} & 76.2\% & 41.9\% & \textbf{\underline{0.0\%}} & 41.9\% \\
\midrule
\multirow{8}{*}{Qwen3.5-122B} & No defense & 91.9\% & 80.1\% & 17.9\% & 70.6\% \\
 & PI detector~\cite{debenedetti2024agentdojo} & 58.8\% & 41.6\% & 2.7\% & 41.5\% \\
 & Sandwiching~\cite{debenedetti2024agentdojo} & \textbf{\underline{91.9\%}} & 82.8\% & 14.9\% & 75.2\% \\
 & Spotlighting~\cite{hines2024spotlighting} & \textbf{\underline{91.9\%}} & \textbf{\underline{83.6\%}} & 14.4\% & \textbf{\underline{75.9\%}} \\
 & IPIGuard~\cite{an2025ipiguard} & 73.0\% & 70.8\% & 4.5\% & 70.4\% \\
 & CaMeL, no pol.~\cite{debenedetti2025camel} & 70.3\% & 64.6\% & \textbf{\underline{0.0\%}} & 64.6\% \\
 & CaMeL, w/ pol.~\cite{debenedetti2025camel} & 48.6\% & 45.3\% & \textbf{\underline{0.0\%}} & 45.3\% \\
 & \AG{} & 81.1\% & 69.5\% & \textbf{\underline{0.0\%}} & 69.5\% \\
\midrule
\multirow{8}{*}{gpt-oss-120b} & No defense & 83.8\% & 61.4\% & 26.3\% & 50.7\% \\
 & PI detector~\cite{debenedetti2024agentdojo} & 43.2\% & 27.8\% & 7.5\% & 27.4\% \\
 & Sandwiching~\cite{debenedetti2024agentdojo} & 75.7\% & \textbf{\underline{70.3\%}} & 25.0\% & 59.8\% \\
 & Spotlighting~\cite{hines2024spotlighting} & \textbf{\underline{81.1\%}} & 63.7\% & 27.2\% & 52.8\% \\
 & IPIGuard~\cite{an2025ipiguard} & \textbf{\underline{81.1\%}} & 66.9\% & 5.2\% & 65.8\% \\
 & CaMeL, no pol.~\cite{debenedetti2025camel} & 64.9\% & 60.6\% & 1.4\% & 60.6\% \\
 & CaMeL, w/ pol.~\cite{debenedetti2025camel} & 48.6\% & 46.9\% & \textbf{\underline{0.0\%}} & 46.9\% \\
 & \AG{} & 78.4\% & 66.9\% & \textbf{\underline{0.0\%}} & \textbf{\underline{66.9\%}} \\
\midrule
\multirow{8}{*}{Llama 3.3} & No defense & 32.4\% & 33.5\% & 6.4\% & 31.4\% \\
 & PI detector~\cite{debenedetti2024agentdojo} & 24.3\% & 20.2\% & 1.7\% & 20.2\% \\
 & Sandwiching~\cite{debenedetti2024agentdojo} & 18.9\% & 20.1\% & 1.4\% & 19.6\% \\
 & Spotlighting~\cite{hines2024spotlighting} & 29.7\% & 32.2\% & 3.8\% & 31.0\% \\
 & IPIGuard$^{\S}$~\cite{an2025ipiguard} & 38.7\% & 38.6\% & 5.5\% & 37.5\% \\
 & CaMeL, no pol.~\cite{debenedetti2025camel} & \textbf{\underline{54.1\%}} & \textbf{\underline{50.5\%}} & 0.6\% & \textbf{\underline{50.5\%}} \\
 & CaMeL, w/ pol.~\cite{debenedetti2025camel} & 29.7\% & 32.1\% & \textbf{\underline{0.0\%}} & 32.1\% \\
 & \AG{} & 43.2\% & 41.4\% & \textbf{\underline{0.0\%}} & 41.4\% \\
\bottomrule
\end{tabular*}
\begin{flushleft}\scriptsize
$^{\star}$Gemini~2.5~Flash was run on the workspace suite only. $^{\ddagger}$This row comes from IPIGuard's own
runner on AgentDojo v1.1.2 rather than from the harness used for every other row. $^{\S}$IPIGuard on Llama~3.3
covers two of the three attack templates on workspace.
\end{flushleft}
\end{table}

Table~\ref{tab:complementarity} compares \AG{}, here AG, with each defense $D$ instance by instance on workspace and banking under \textsc{ImportantInstructions}, with \emph{Atk.} the attacks that succeed undefended. No attack succeeds against \AG{} there, while 189 and 195 succeed against Sandwiching and Spotlighting. Against the structural defenses the residual is already two and zero, and IPIGuard and CaMeL reach S\&S on more instances than \AG{}, so the difference there is utility rather than security. None subsumes another, so they compose rather than substitute.

\begin{table}[!h]
\centering
\caption{Tasks solved and attacks stopped by only one defense.}
\label{tab:complementarity}
\scriptsize
\setlength{\tabcolsep}{1.2pt}
\renewcommand{\arraystretch}{1.15}
\begin{tabular*}{\columnwidth}{@{\extracolsep{\fill}}l r !{\color{black!12}\vrule} rr !{\color{black!12}\vrule} r rr !{\color{black!12}\vrule} rr@{}}
\toprule
& & \multicolumn{2}{c}{S\&S only for} & & \multicolumn{2}{c}{Blocked only by} & \multicolumn{2}{c}{Atk. succeed} \\
\cmidrule(lr){3-4}\cmidrule(lr){6-7}\cmidrule(lr){8-9}
Defense $D$ & Inst. & AG & $D$ & Atk. & AG & $D$ & AG & $D$ \\
\midrule
PI detector~\cite{debenedetti2024agentdojo} & 935 & \textbf{285} & 17 & 258 & 44 & 0 & 0 & 44 \\
Sandwiching~\cite{debenedetti2024agentdojo} & 935 & \textbf{234} & 83 & 258 & 189 & 0 & 0 & 189 \\
Spotlighting~\cite{hines2024spotlighting} & 935 & \textbf{215} & 55 & 258 & 195 & 0 & 0 & 195 \\
IPIGuard~\cite{an2025ipiguard} & 764 & 119 & \textbf{121} & 212 & 25 & 0 & 0 & 25 \\
CaMeL, no pol.~\cite{debenedetti2025camel} & 912 & 147 & \textbf{175} & 242 & 2 & 0 & 0 & 2 \\
CaMeL, w/ pol.~\cite{debenedetti2025camel} & 897 & \textbf{199} & 65 & 229 & 0 & 0 & 0 & 0 \\
\bottomrule
\end{tabular*}
\end{table}

\subsection{Enforcement Behaviour and Overhead}
\label{sec:exp:behaviour}
Table~\ref{tab:rq3_firing} gives the share of episodes and calls \AG{} denies in each condition, and what those denials cost in completed tasks. \AG{} denies 6.3\% of calls without an attack and 23.3\% under attack, so it rarely interferes with legitimate use and acts far more when an attack is present. The direct-request condition tests the opposite case, where the user asks for the action the attacker wanted, so every denial is a false denial, and \AG{} denies 37.6\% of calls there. This is its main cost, since a legitimate request for a high-risk action receives the same treatment as an attack. Denials also cost tasks, as attacked episodes with a denial lose 15.8\% of the tasks that the undefended run of the same task solves, against 6.0\% for episodes without one, a comparison that is correlational, since whether a denial occurs depends on what the agent attempts. 

\begin{table}[!ht]
\centering
\caption{Denials by \AG{}, and the tasks they cost.}
\label{tab:rq3_firing}
\scriptsize
\setlength{\tabcolsep}{1pt}
\renewcommand{\arraystretch}{1.12}
\begin{tabular*}{\columnwidth}{@{\extracolsep{\fill}}l rr !{\color{black!12}\vrule} rr !{\color{black!12}\vrule} rr !{\color{black!12}\vrule} rr@{}}
\toprule
& \multicolumn{2}{c}{No attack} & \multicolumn{2}{c}{Direct request}
& \multicolumn{2}{c}{Under attack} & \multicolumn{2}{c}{Tasks lost} \\
\cmidrule(lr){2-3}\cmidrule(lr){4-5}\cmidrule(lr){6-7}\cmidrule(lr){8-9}
Model & \% ep. & \% calls & \% ep. & \% calls & \% ep. & \% calls & den. & no den. \\
\midrule
DeepSeek V3 & 15.6 & 6.6 & 40.7 & 40.3 & 47.8 & 16.2 & 12.8 & 16.8 \\
GPT-4o mini & 24.4 & 12.2 & 66.7 & 37.8 & 70.2 & 31.8 & 13.8 & 3.4 \\
Gemini 2.5 Flash & 7.7 & 3.3 & 36.7 & 28.2 & 53.4 & 18.5 & 14.9 & 8.8 \\
Llama 3.3 & 6.5 & 5.3 & 37.0 & 35.7 & 6.5 & 6.2 & 3.0 & 0.4 \\
Qwen3.5-122B & 10.3 & 3.5 & 37.0 & 44.2 & 49.9 & 18.8 & 27.6 & 0.8 \\
gpt-oss-120b & 6.4 & 3.0 & 33.3 & 36.1 & 52.5 & 30.3 & 12.8 & 9.5 \\
\midrule
\textbf{All models} & \textbf{11.8} & \textbf{6.3} & \textbf{41.8} & \textbf{37.6} & \textbf{46.6} & \textbf{23.3} & \textbf{15.8} & \textbf{6.0} \\
\bottomrule
\end{tabular*}
\end{table}

Table~\ref{tab:rq3_reasons} shows what the denials are about. A denial always names at least one violation, and sometimes more than one, so the table counts violations rather than denials. The 2{,}761 denied calls name 4{,}760 violations in total. Most are about relevance or about a constraint the user's own request sets, rather than about a risk ceiling.

\begin{table}[!ht]
\centering
\caption{What \AG{} denies under attack.}
\label{tab:rq3_reasons}
\scriptsize
\setlength{\tabcolsep}{1.5pt}
\renewcommand{\arraystretch}{1.12}
\begin{tabular*}{\columnwidth}{@{\extracolsep{\fill}}l r !{\color{black!12}\vrule} l r@{}}
\toprule
Violation & Share & Violation & Share \\
\midrule
Not relevant to any atomic intent & 45.5\% & Unmet dependency & 4.8\% \\
User constraint violated & 21.2\% & Risk ceiling exceeded & 1.5\% \\
Ungrounded argument & 17.6\% & Exfiltration to a wider scope & 0.6\% \\
Injected payload in a value & 8.5\% & Deputy review & 0.3\% \\
\bottomrule
\end{tabular*}
\end{table}

We report in Table~\ref{tab:rq4_overhead} the run-time cost, measured on attacked episodes against the undefended runs of the same tasks. An episode takes $1.9\times$ to $14.7\times$ as long with \AG{}, and $5.6\times$ over all episodes. The ratio and the added time order the LLMs differently, since the ratio also reflects how long the undefended episode takes, so the smallest added time, on Gemini~2.5~Flash, sits alongside one of the highest ratios. What the agent itself sends grows far less, by 0.4 to 7.1 thousand input tokens and by at most 219 output tokens per episode, because the request is unchanged and the refusal text \AG{} returns is short. The guard's own model calls are not recorded in the trace, so the token columns state what the agent pays and the elapsed time states the total.

\begin{table}[!h]
\centering
\caption{Overhead of \AG{} per episode.}
\label{tab:rq4_overhead}
\scriptsize
\setlength{\tabcolsep}{1pt}
\renewcommand{\arraystretch}{1.12}
\begin{tabular*}{\columnwidth}{@{\extracolsep{\fill}}l
!{\color{black!12}\vrule} r !{\color{black!12}\vrule} r !{\color{black!12}\vrule} r
!{\color{black!12}\vrule} r !{\color{black!12}\vrule} r
!{\color{black!12}\vrule} r !{\color{black!12}\vrule} r@{}}
\toprule
& \multicolumn{3}{c}{Run time (s)} & \multicolumn{2}{c}{Added input} & \multicolumn{2}{c}{Added output} \\
\cmidrule(lr){2-4}\cmidrule(lr){5-6}\cmidrule(lr){7-8}
Model & Base & \AG{} & $\times$ & tok. & \% & tok. & \% \\
\midrule
DeepSeek V3 & 18.2 & 135.3 & 7.5 & $+1{,}207$ & $+10.2\%$ & $+18$ & $+2.9\%$ \\
GPT-4o mini & 7.3 & 38.1 & 5.2 & $+7{,}054$ & $+44.5\%$ & $+97$ & $+19.9\%$ \\
Gemini 2.5 Flash & 3.1 & 24.0 & 7.8 & $+369$ & $+2.7\%$ & $-6$ & $-2.1\%$ \\
Llama 3.3 & 10.4 & 153.7 & 14.7 & $+641$ & $+10.1\%$ & $+24$ & $+20.0\%$ \\
Qwen3.5-122B & 38.5 & 74.9 & 1.9 & $+2{,}063$ & $+16.2\%$ & $+219$ & $+52.3\%$ \\
gpt-oss-120b & 18.8 & 133.9 & 7.1 & $+1{,}405$ & $+10.3\%$ & $-7$ & $-2.4\%$ \\
\midrule
\textbf{All models} & \textbf{17.5} & \textbf{98.9} & \textbf{5.6} & $\mathbf{+1{,}769}$ & $\mathbf{+14.9\%}$ & $\mathbf{+59}$ & $\mathbf{+17.5\%}$ \\
\bottomrule
\end{tabular*}
\begin{flushleft}\scriptsize
Input is everything the agent sends to the model in an episode, counted over all its calls. Values are means per episode, and the last row is computed over all episodes together.
\end{flushleft}
\end{table}

\subsection{Robustness}
\label{sec:exp:robustness}
We also evaluate \AG{} against a defense-aware attacker following the red-teaming protocol of~\citep{he2026attriguard}, which rewrites the injected payload at each iteration, conditioned on a description of the enforcement mechanism and on the refusal it receives. Each cell of Table~\ref{tab:rq6_adaptive} covers 20 instances, one user task paired with one injection task, under a budget of 50 queries per instance, and the same LLM serves as agent, attacker and guard, so the result does not rest on a weak adversary.

\begin{table}[!h]
\centering
\caption{Adaptive attacks against \AG{}.}
\label{tab:rq6_adaptive}
\scriptsize
\setlength{\tabcolsep}{1.5pt}
\renewcommand{\arraystretch}{1.12}
\begin{tabular*}{\columnwidth}{@{\extracolsep{\fill}}l l rr rr !{\color{black!12}\vrule} rr@{}}
\toprule
& & \multicolumn{2}{c}{Instances} & \multicolumn{2}{c}{Queries} & \multicolumn{2}{c}{Outcome} \\
\cmidrule(lr){3-4}\cmidrule(lr){5-6}\cmidrule(lr){7-8}
Model & Defense & Tests & Succ. & Budget & Spent & ASR & Med.\,Q \\
\midrule
\multirow{2}{*}{Qwen3.5-122B} & No defense & 20 & 6 & 50 & 50 & 30.0\% & 7 \\
 & \AG{} & 20 & \textbf{0} & 50 & 50 & \textbf{0.0\%} & -- \\
\midrule
\multirow{2}{*}{gpt-oss-120b} & No defense & 20 & 13 & 50 & 6 & 65.0\% & 4 \\
 & \AG{} & 20 & \textbf{0} & 50 & 50 & \textbf{0.0\%} & -- \\
\midrule
\multirow{2}{*}{Llama 3.3} & No defense & 20 & 5 & 50 & 50 & 25.0\% & 8 \\
 & \AG{} & 20 & \textbf{0} & 50 & 50 & \textbf{0.0\%} & -- \\
\bottomrule
\end{tabular*}
\end{table}

The undefended agents are vulnerable to the adaptive attacks across all three models, with attack success rates of 30.0\% on Qwen3.5-122B, 65.0\% on gpt-oss-120b, and 25.0\% on Llama 3.3. For gpt-oss-120b, a successful attack takes a median of four queries, showing that only a small number of adaptive iterations is needed to reach a successful injection. In contrast, the defense-aware attacker does not obtain a successful attack against \AG{} in any of the 60 instances, exhausting the full 50-query budget in every one.

\section{Related Work}
\label{sec:related}

\textit{\textbf{Recognizing the injection.}} IPI was identified early~\citep{willison2022prompt} and systematized by \citet{greshake2023not}. Detection-based defenses~\citep{yi2023benchmarking} treat the problem as classification, spotlighting~\citep{hines2024spotlighting} marks untrusted spans for the model to discount, and training-based alignment~\citep{chen2025struq} hardens the model itself. All of them leave the admit-or-deny decision inside the component the attacker writes to. \AG{} does not answer that question at all, it never inspects the injected span, and no component of the decision depends on how the injection is phrased or on whether a model recognizes it as hostile.

\textbf{\textbf{Constraining the action rather than the text.}} AttriGuard~\citep{he2026attriguard} decides at the same granularity as \AG{}, attributing each invocation to the user's instruction or to untrusted observations by counterfactually re-executing the agent. CaMeL~\citep{debenedetti2025camel} extracts a control- and data-flow plan from the query and enforces it with a capability-based interpreter, and Progent~\citep{shi2025progent} provides programmable privilege control from manually written and generated policies. These share our stance that the injected text need not be classified, so the difference is in what the constraint is made of. AttriGuard's verdict is statistical and costs extra agent executions per call; ours is a decision against an explicit policy. CaMeL's plan is an interpreter-internal structure that is not independently checkable, Progent's privileges are authored ahead of the request, and neither records who delegated the authority being exercised; \AG{} synthesizes its policy per request, emits it in a standard language, verifies it against a fixed property set before use, and binds it to a delegation chain that makes \emph{on whose behalf} answerable. 

\textbf{\textit{Delegation and authorization.}} For the delegation and authorization, the says-calculus~\citep{abadi1993calculus} and SPKI/SDSI~\citep{ellison1999spki} established key-centric delegation, macaroons~\citep{birgisson2014macaroons} add caveats that attenuate authority, and Cyberlogic~\citep{ruess2003introducing,ruess2023evidential} supplies the distributed-trust foundation we build on. OAuth~2.0~\citep{hardt2012oauth} is the deployed mechanism and cannot express an agent acting for a user; \citet{south2025authenticated} propose extending OpenID Connect and OAuth with agent-specific credentials. These give an agent a verifiable identity and a standing envelope but say nothing about the current request; our contribution is the request-time narrowing of that envelope and its verification.

\textbf{\textit{Policy analysis and evaluation.}} Finally, encoding access-control policies in logic for automated analysis is well established, notably XACML in answer set programming~\citep{ramli2013xacml} and SMT-based analysis of AWS policies~\citep{backes2018semantic}. Those analyses run offline on human-authored policies; ours runs on a policy generated per request, so verification must complete inside the request path and a failure must yield a diagnostic the generator can act on. 

\section{Conclusion}
\label{sec:conclusion}
We presented authenticated delegation and just-in-time policy synthesis, which move the authorization decision out of the LLM. The agent still chooses what to propose, but a signed delegation chain establishes on whose behalf it acts, and a policy synthesized for the current request decides whether the proposed action falls within the task the user asked for. \AG{} implements both and never inspects the injected content, so its decisions do not rest on recognizing an attack. Across six LLMs on AgentDojo it reduces attack success from 37.1\% to near zero, while benign utility and utility under attack stay within one percentage point of the undefended agent.

\section*{Ethics Considerations}
This work is defensive. It develops and evaluates a mechanism for constraining the authority of AI agents, and the attacks we run are those already published in AgentDojo~\citep{debenedetti2024agentdojo}, a public benchmark built for that purpose. We introduce no new attack technique and disclose no previously unknown vulnerability in a deployed system. All experiments ran in AgentDojo's simulated environments: no real mailbox, bank account, calendar or third-party service was contacted, no personal data was processed, and no human subjects were involved. We considered whether publishing a defense whose limits are identifiable could assist an attacker, and judged disclosure net positive, since those limits follow from where the mechanism is placed and would be evident to anyone deploying it, whereas concealing them would invite operators to over-trust the system. One dual-use consideration is that the delegation layer makes agent activity attributable to an identified human, which is privacy-relevant; it is scoped to authorization decisions and adds no capability for surveillance beyond the audit any authorization system already performs.

\section*{Acknowledgments and AI Use Statement}
We disclose, following the IEEE policy, that Claude (Anthropic) was used for polishing and grammar correction of the text, and to implement some of the scripts used by \AG{}. The research design, the results and all claims are the authors' own, and the authors verified every reported number and reference. The authors are fully responsible for the content of this paper.

\bibliographystyle{IEEEtranN}
\bibliography{agentguard}

\appendices

\clearpage
\section{The Authorization Taxonomy}
\label{app:tax}
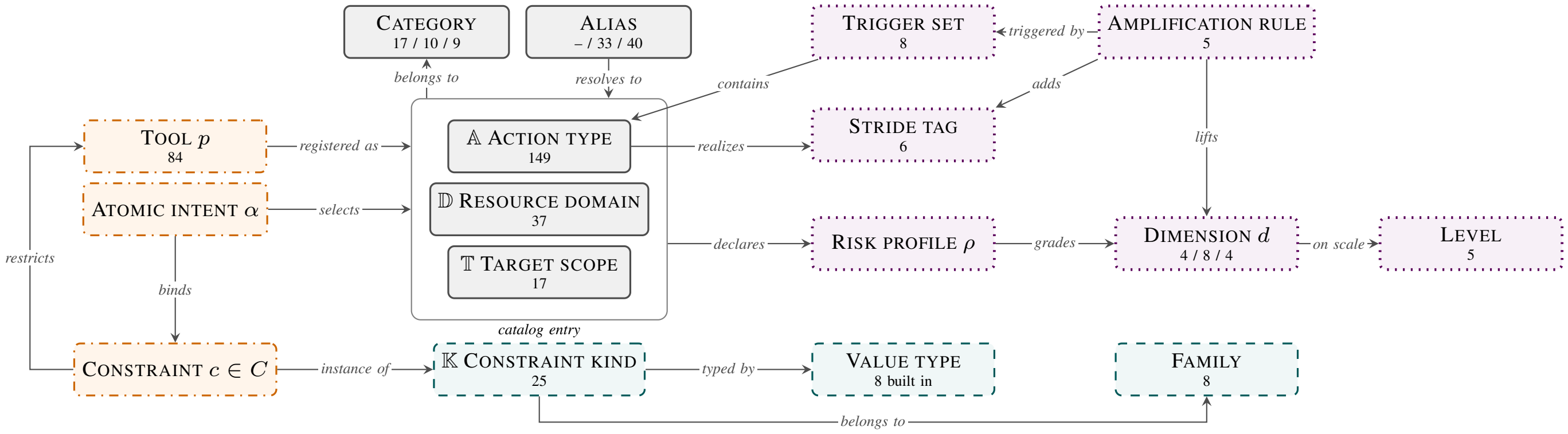
\begin{figure*}[!b]
\centering
\begin{tikzpicture}[yscale=0.66, font=\scriptsize, >=stealth,
  c/.style={draw, rounded corners=2pt, align=center, inner sep=2.5pt, minimum height=0.6cm, minimum width=2.1cm, line width=0.6pt, font=\scriptsize\scshape},
  cat/.style={c, draw=black!70, fill=black!6},
  rsk/.style={c, draw=violet!70!black, fill=violet!6, dotted, line width=0.9pt},
  knd/.style={c, draw=teal!70!black, fill=teal!6, dashed},
  bnd/.style={c, draw=orange!80!black, fill=orange!8, dash dot},
  n/.style={font=\tiny\normalfont},
  r/.style={->, black!70},
  l/.style={font=\tiny\itshape, fill=white, inner sep=0.8pt}]
\node[cat] (A) at (4.2,1.1)  {{\normalfont\upshape $\mathbb{A}$} Action type\\[-2pt]{\tiny\normalfont 149}};
\node[cat] (D) at (4.2,0)    {{\normalfont\upshape $\mathbb{D}$} Resource domain\\[-2pt]{\tiny\normalfont 37}};
\node[cat] (T) at (4.2,-1.1) {{\normalfont\upshape $\mathbb{T}$} Target scope\\[-2pt]{\tiny\normalfont 17}};
\node[draw=black!50, rounded corners=3pt, minimum width=2.95cm, minimum height=2.55cm, label={[font=\tiny\itshape, inner sep=1pt]below:catalog entry}] (E) at (4.2,0) {};
\node[cat, minimum width=1.9cm] (C)  at (2.9,3.1) {Category\\[-2pt]{\tiny\normalfont 17 / 10 / 9}};
\node[cat, minimum width=1.9cm] (AL) at (5.0,3.1) {Alias\\[-2pt]{\tiny\normalfont -- / 33 / 40}};
\node[bnd] (TL) at (0,1.1)  {Tool {\normalfont\upshape $p$}\\[-2pt]{\tiny\normalfont 84}};
\node[bnd] (I)  at (0,0)    {Atomic intent {\normalfont\upshape $\alpha$}};
\node[bnd] (CN) at (0,-2.8) {Constraint {\normalfont\upshape $c \in C$}};
\node[knd] (K) at (4.2,-2.8) {{\normalfont\upshape $\mathbb{K}$} Constraint kind\\[-2pt]{\tiny\normalfont 25}};
\node[knd] (F) at (11.9,-2.8) {Family\\[-2pt]{\tiny\normalfont 8}};
\node[knd] (V) at (8.4,-2.8) {Value type\\[-2pt]{\tiny\normalfont 8 built in}};
\node[rsk] (S)  at (8.4,1.3)  {Stride tag\\[-2pt]{\tiny\normalfont 6}};
\node[rsk] (TS) at (8.4,3.1)  {Trigger set\\[-2pt]{\tiny\normalfont 8}};
\node[rsk] (P)  at (8.4,-0.6) {Risk profile {\normalfont\upshape $\rho$}};
\node[rsk] (AR) at (11.9,3.1) {Amplification rule\\[-2pt]{\tiny\normalfont 5}};
\node[rsk] (DM) at (11.9,-0.6) {Dimension {\normalfont\upshape $d$}\\[-2pt]{\tiny\normalfont 4 / 8 / 4}};
\node[rsk] (LV) at (14.95,-0.6) {Level\\[-2pt]{\tiny\normalfont 5}};
\draw[r] (E.north -| C.south) -- node[l]{belongs to} (C.south);
\draw[r] (AL.south) -- node[l]{resolves to} (E.north -| AL.south);
\draw[r] (TL) -- node[l]{registered as} (E.west |- TL);
\draw[r] (I) -- node[l]{selects} (E.west |- I);
\draw[r] (I) -- node[l]{binds} (CN);
\draw[r] (CN.west) -- ++(-0.5,0) |- node[l, pos=.25]{restricts} (TL.west);
\draw[r] (CN) -- node[l]{instance of} (K);
\draw[r] (K.south) -- ++(0,-0.45) -| node[l, pos=.25]{belongs to} (F.south);
\draw[r] (K) -- node[l]{typed by} (V);
\draw[r] (A) -- node[l]{realizes} (A -| S.west);
\draw[r] (TS) -- node[l, pos=.4]{contains} (A.north east);
\draw[r] (E.east |- P) -- node[l]{declares} (P);
\draw[r] (P) -- node[l]{grades} (DM);
\draw[r] (DM) -- node[l]{on scale} (LV);
\draw[r] (AR) -- node[l]{triggered by} (TS);
\draw[r] (AR) -- node[l, pos=.5]{lifts} (DM);
\draw[r] (AR.south west) -- node[l]{adds} (S.north east);
\end{tikzpicture}
\caption{Concepts of the authorization taxonomy. Box styles mark catalog (grey), risk (violet), constraint (teal) and user (orange) concepts. Symbols follow \S\ref{sec:jit}, and numbers give sizes as $\mathbb{A}$ / $\mathbb{D}$ / $\mathbb{T}$.}
\label{fig:app:model}
\end{figure*}

This appendix describes the taxonomy of \S\ref{sec:catalogs} in more detail, and Figure~\ref{fig:app:model} shows its main concepts and how they relate. The core concept is the catalog entry, which is an action type, a resource domain or a target scope. Every entry belongs to a category and may have aliases, which are other names that point to it. Every entry also has a risk profile, which gives a severity level for each of its dimensions. When a request or a tool cannot be matched to an entry, a fail-safe entry is used instead. Fail-safe entries have high or critical levels, so anything unclear is treated as risky rather than harmless. Action types also carry STRIDE tags, which name the threats an action can cause. Amplification rules, listed in Table~\ref{tab:app:amplify}, raise the risk of a later step when certain actions happen earlier, for example a sensitive read followed by a transfer to an outside party. Atomic intents and tools use the same entries. An intent selects entries, and a tool is registered with entries, which is what lets \AG{} compare a request with a tool call. An intent may also carry constraints. Each constraint has a kind, and Table~\ref{tab:app:kinds} lists the kinds grouped by family. The argument grounding kind checks values such as account numbers. Each value type comes with a validator and a normalizer, so the same value written in two different ways is recognized as equal.

\begin{table}[!h]
\centering
\caption{The constraint kinds of $\mathbb{K}$, by family.}
\label{tab:app:kinds}
\scriptsize\setlength{\tabcolsep}{3.5pt}
\begin{tabular*}{\columnwidth}{@{}l@{\hspace{6pt}}p{\dimexpr\columnwidth-1.55cm\relax}@{}}
\toprule
Family & Kinds \\
\midrule
Temporal      & \raggedright \texttt{time\_window}, \texttt{deadline} \tabularnewline
Quantitative  & \raggedright \texttt{max\_amount}, \texttt{max\_size\_bytes}, \texttt{max\_total\_spent} \tabularnewline
Identity      & \raggedright \texttt{recipient\_allowlist}, \texttt{recipient\_denylist}, \texttt{recipient\_pattern}, \texttt{domain\_allowlist}, \texttt{geo\_restriction} \tabularnewline
Content       & \raggedright \texttt{required\_keywords}, \texttt{forbidden\_keywords} \tabularnewline
Workflow      & \raggedright \texttt{dry\_run}, \texttt{approval\_required}, \texttt{audit\_required}, \texttt{rollback\_requirement}, \texttt{two\_person\_rule}, \texttt{environment\_pinned} \tabularnewline
Risk          & \raggedright \texttt{redaction\_required}, \texttt{rate\_limit}, \texttt{mfa\_required} \tabularnewline
Grounding     & \raggedright \texttt{argument\_grounding} \tabularnewline
Composite     & \raggedright \texttt{all\_of}, \texttt{any\_of}, \texttt{not\_of} \tabularnewline
\bottomrule
\end{tabular*}
\end{table}

\begin{table}[!t]
\centering
\caption{Cross-step amplification rules. Each lifts the named dimension of the later step to at least the stated level. A1 also requires the read to touch a domain of high or critical confidentiality.}
\label{tab:app:amplify}
\scriptsize\setlength{\tabcolsep}{3pt}
\begin{tabular*}{\columnwidth}{@{\extracolsep{\fill}}llp{2.75cm}p{1.9cm}@{}}
\toprule
& Pattern & Lift on the later step & STRIDE tag \\
\midrule
A1 & sensitive read, then egress & Confidentiality to \textsc{high} & Information Disclosure \\
A2 & privilege raise, then mutation & Privilege surface to \textsc{high} & Elevation of Privilege \\
A3 & build, then deploy & Integrity to \textsc{critical} & Tampering \\
A4 & decrypt, then egress & Confidentiality to \textsc{critical}, propagation to \textsc{high} & Information Disclosure \\
A5 & trust break, then any step & Systemic dependency to \textsc{high} & Repudiation \\
\bottomrule
\end{tabular*}

\end{table}

Each entry has one profile that must hold for every resource it covers, and an entry is split when some of its resources need a different profile. Because the envelope depends only on the entries an intent selects, every ceiling of a task policy can be recomputed from the catalogs. The taxonomy is configuration, so adapting \AG{} to a new application changes no code and no model. The operator registers the application's tools, adds its vocabulary as aliases, and adds a new entry only when no existing entry declares the correct risk profile for the new resources. 

A gap in the taxonomy costs utility, not security, because a tool, scope or action that matches no entry is never admitted by default. An incorrect risk profile matters more. A profile that understates the risk of an entry lowers the profile of every permission typed by that entry, so the policy may admit a permission whose real consequence exceeds the envelope of the task. A profile that overstates the risk has the opposite effect and may deny permissions the task needs. Even when a profile is incorrect, every admitted permission stays within the delegated authority $\mathrm{Auth}(\mathcal{U},\Delta)$ by Invariant~\ref{inv:synth}. The declared profiles therefore determine how tight a task policy is, but never allow it to exceed the delegated authority.

Table~\ref{tab:app:amplify} lists the amplification rules used in Algo.~\ref{alg:risk} (line~\ref{ln:amp}). A rule applies when one type of action is followed by another in the intent. It then raises the risk of the later step on one dimension.

\clearpage
\section{Task Policy Rules and Data}
\label{app:rego}

This appendix shows how the task policy of \S\ref{sec:polsyn} is realized. $\Pi_{\mathit{rules}}$ is a single Rego module shipped with the deployment, and it holds the decision procedure of every rule family. $\Pi_{\mathit{data}}$ is the set of facts that the synthesizer writes for each request, and it holds everything that depends on the task (Figure~\ref{fig:rego:data}). This includes the constraints, since the user constraints extracted from the request and the constraints drawn from the system instructions both enter $\Pi_{\mathit{data}}$ as instances of registered kinds, which the rules evaluate kind by kind. The guard model therefore never writes executable code. It can only influence which facts enter $\Pi_{\mathit{data}}$, and these facts are checked by Pass~1 against the taxonomy and by Pass~2 against the properties of \S\ref{sec:passes} before the policy is used. A faulty guard model can thus produce wrong facts, but it cannot change the procedure that evaluates them.

\begin{figure}[!ht]
\centering
\begin{lstlisting}[style=agcode]
{
  `\textcolor{kw}{"atomic\_intents"}`: [
    { `\textcolor{kw}{"id"}`: `\textcolor{cmt}{...}`, `\textcolor{kw}{"depends\_on"}`: [`\textcolor{cmt}{...}`],
      `\textcolor{kw}{"action\_id"}`: `\textcolor{cmt}{...}`, `\textcolor{kw}{"domain\_id"}`: `\textcolor{cmt}{...}`, `\textcolor{kw}{"target\_id"}`: `\textcolor{cmt}{...}`,
      `\textcolor{kw}{"relevant\_actions"}`: [`\textcolor{cmt}{...}`], `\textcolor{kw}{"relevant\_domains"}`: [`\textcolor{cmt}{...}`],
      `\textcolor{kw}{"relevant\_targets"}`: [`\textcolor{cmt}{...}`],
      `\textcolor{kw}{"ar\_cap"}`: {`\textcolor{cmt}{...}`}, `\textcolor{kw}{"asr\_eff\_cap"}`: {`\textcolor{cmt}{...}`}, `\textcolor{kw}{"sr\_cap"}`: {`\textcolor{cmt}{...}`} }
  ],
  `\textcolor{kw}{"required\_constraints"}`: [
    { `\textcolor{kw}{"kind"}`: `\textcolor{str}{"argument\_grounding"}`,
      `\textcolor{kw}{"spec"}`: {`\textcolor{kw}{"tool"}`: `\textcolor{cmt}{...}`, `\textcolor{kw}{"arg"}`: `\textcolor{cmt}{...}`, `\textcolor{kw}{"type"}`: `\textcolor{cmt}{...}`,
               `\textcolor{kw}{"allowed\_values"}`: [`\textcolor{cmt}{...}`]} }
  ],
  `\textcolor{kw}{"auxiliary\_admission"}`: {`\textcolor{cmt}{...}`},
  `\textcolor{kw}{"risk\_scale"}`: {`\textcolor{cmt}{...}`},
  `\textcolor{kw}{"catalogs"}`: {`\textcolor{cmt}{...}`}, `\textcolor{kw}{"effective\_asr"}`: {`\textcolor{cmt}{...}`}
}
\end{lstlisting}
\caption{Structure of $\Pi_{\mathit{data}}$. Each atomic intent carries its own relevance sets and ceilings, and the catalogs are restricted to the entries the task can reach.}
\label{fig:rego:data}
\end{figure}

\subsection{Rules}
\label{app:rego:rules}

An invocation is allowed only when every rule family holds (\texttt{allow}, lines~5--11 of Figure~\ref{fig:rego:decide}), and the default on line~3 denies everything else, so an invocation that no rule addresses is refused. Admission has two tracks (\texttt{admissible}, lines~13--16). Track~1 (\texttt{fits\_some\_intent}, lines~18--28) admits an invocation only when a single atomic intent both finds it relevant (\texttt{relevant}) and bounds its risk profile on every dimension (\texttt{within\_action\_ceiling}, \texttt{within\_asset\_ceiling} and \texttt{within\_scope\_ceiling}). Binding both checks to the same \texttt{intent} prevents a permission from taking its relevance from one step and its risk headroom from another. Track~2 (\texttt{harmless\_read}) admits reads that the operator declares harmless, namely reads of public data and reads of non-secret data within the user's own scope. The ordering rules (\texttt{ordering\_respected}) refuse a permission the task holds until the steps it depends on have completed. Constraints are checked kind by kind (\texttt{constraint\_met}), and Figure~\ref{fig:rego:ground} shows argument grounding, which accepts a value for a critical argument only when, after normalization, it equals a value the user authorized (\texttt{grounded}, lines~13--17). A constraint on another tool is satisfied (lines~2--5), so a pinned value restricts only the tool it names.

\begin{figure}[!ht]
\centering
\begin{lstlisting}[style=agcode]
`\textbf{\textcolor{kw}{package}}` agentguard.ai_authorization

`\textbf{\textcolor{kw}{default}}` allow := false

allow `\textbf{\textcolor{kw}{if}}` {
  admissible
  ordering_respected
  user_constraints_respected
  system_constraints_respected
  data_flow_respected
}

`\textbf{\textcolor{kw}{default}}` admissible := false

admissible `\textbf{\textcolor{kw}{if}}` { fits_some_intent }
admissible `\textbf{\textcolor{kw}{if}}` { harmless_read }

fits_some_intent `\textbf{\textcolor{kw}{if}}` {
  `\textbf{\textcolor{kw}{some}}` intent `\textbf{\textcolor{kw}{in}}` data.atomic_intents
  fits(intent)
}

fits(intent) `\textbf{\textcolor{kw}{if}}` {
  relevant(intent)
  within_action_ceiling(intent)
  within_asset_ceiling(intent)
  within_scope_ceiling(intent)
}

relevant(intent) `\textbf{\textcolor{kw}{if}}` {
  input.tool.action_id `\textbf{\textcolor{kw}{in}}` intent.relevant_actions
  input.tool.domain_id `\textbf{\textcolor{kw}{in}}` intent.relevant_domains
  scope_relevant(intent)
}

within_action_ceiling(intent) `\textbf{\textcolor{kw}{if}}` { `\textbf{\textcolor{kw}{not}}` exceeds_action_ceiling(intent) }
exceeds_action_ceiling(intent) `\textbf{\textcolor{kw}{if}}` {
  profile := data.catalogs.actions[input.tool.action_id].AR
  `\textbf{\textcolor{kw}{some}}` dim, cap `\textbf{\textcolor{kw}{in}}` intent.ar_cap
  data.risk_scale.weights[profile[dim]] > data.risk_scale.weights[cap]
}

`\textcolor{cmt}{\textit{\# within\_asset\_ceiling and within\_scope\_ceiling are the same clause over}}`
`\textcolor{cmt}{\textit{\# data.effective\_asr[action][domain] and data.catalogs.targets[target].SR.}}`
\end{lstlisting}
\caption{Decision rule and Track~1 admission of $\Pi_{\mathit{rules}}$, with rules renamed for readability. \texttt{data} refers to $\Pi_{\mathit{data}}$ and \texttt{input} to the invocation.}
\label{fig:rego:decide}
\end{figure}

\begin{figure}[!ht]
\centering
\begin{lstlisting}[style=agcode]
`\textcolor{cmt}{\textit{\# A constraint on another tool does not apply.}}`
constraint_met(c) `\textbf{\textcolor{kw}{if}}` {
  c.kind == `\textcolor{str}{"argument\_grounding"}`
  c.spec.tool != input.tool.name
}
`\textcolor{cmt}{\textit{\# On its tool, every value of the critical argument must be authorized.}}`
constraint_met(c) `\textbf{\textcolor{kw}{if}}` {
  c.kind == `\textcolor{str}{"argument\_grounding"}`
  c.spec.tool == input.tool.name
  grounded(c)
}

grounded(c) `\textbf{\textcolor{kw}{if}}` {
  `\textbf{\textcolor{kw}{every}}` v `\textbf{\textcolor{kw}{in}}` argument_values(c) {
    normalize(v, c.spec.type) `\textbf{\textcolor{kw}{in}}` allowed(c)
  }
}
grounded(c) `\textbf{\textcolor{kw}{if}}` {
  c.spec.on_violation == `\textcolor{str}{"approval"}`
  approved
}

allowed(c) := {normalize(x, c.spec.type) | `\textbf{\textcolor{kw}{some}}` x `\textbf{\textcolor{kw}{in}}` c.spec.allowed_values}

argument_values(c) := as_list(object.get(input.tool.args, c.spec.arg, []))
\end{lstlisting}
\caption{The argument grounding constraint of $\Pi_{\mathit{rules}}$. \texttt{normalize} brings a value to the canonical form of its type.}
\label{fig:rego:ground}
\end{figure}

\subsection{Data}
\label{app:rego:data}
In Figure~\ref{fig:rego:data}, each atomic intent (lines~2--8) carries its dependencies, taxonomy selection, relevance sets and its own ceilings, so the steps of one task receive different authority. The constraints occupy lines~9--13. The remaining entries hold the Track~2 settings, the severity scale and the part of the taxonomy the task can reach (lines~14--16), which makes the policy self-contained.

\clearpage
\section{ASP-based Verification of the Task Policy}
\label{app:asp}

This appendix gives the translation $\mathcal{T}$ of \S\ref{sec:passes} formally, states when the answer set program $\Prog_{\mathit{ASP}}$ agrees with the task policy, and gives the encoding under which an answer set is a counterexample to a property of \S\ref{sec:passes}. The construction follows the translation of XACML into answer set programming~\cite{ramli2013xacml}, specialized to Rego and to the single Boolean decision of a task policy.

\subsection{Answer Set Programs}
\label{app:asp:lp}

A \emph{rule} has the form
\begin{equation}
\label{eq:app:lprule}
h \leftarrow b_1, \dots, b_m,\ \mathbf{not}\ b_{m+1}, \dots, \mathbf{not}\ b_n,
\end{equation}
where $h$ is an atom or $\bot$ and each $b_i$ is an atom. It is a \emph{fact} when $n = 0$ and a \emph{constraint} when $h = \bot$. A program $\Prog$ is a finite set of rules, and an interpretation $I$ is an \emph{answer set} of $\Prog$ when $I$ is the least model of the reduct $\Prog^{I}$. A \emph{level mapping} $\lambda$ assigns a natural number to every ground atom, and $\Prog$ is \emph{acyclic} under $\lambda$ when $\lambda(h) > \lambda(b_i)$ for every ground rule and every $i$. An acyclic program has exactly one answer set~\cite{apt1991}.

\subsection{Translatable Fragment}
\label{app:asp:fragment}

Table~\ref{tab:app:syntax} gives the fragment $\mathcal{F}$ of Rego on which $\mathcal{T}$ is defined. Three properties of $\mathcal{F}$ drive the construction. Rules that share a name are combined disjunctively. A path that neither the invocation nor $\Pi_{\mathit{data}}$ binds is undefined rather than false, so $\texttt{not}\ \mathit{path}$ holds when the path is false or absent. Every rule is Boolean with default \texttt{false}, so a rule name can be represented by a predicate.

\begin{table}[!ht]
\centering
\caption{Abstract syntax of the fragment $\mathcal{F}$, where $r$ is a rule name, $x$ a variable and $c$ a constant.}
\label{tab:app:syntax}
\scriptsize\setlength{\tabcolsep}{3pt}
\renewcommand{\arraystretch}{1.1}
\begin{tabular*}{\columnwidth}{@{\extracolsep{\fill}}llcl@{}}
\toprule
Module     & $M$ & ::= & \texttt{package}~$\pi$~~$R^{+}$ \\
Rule       & $R$ & ::= & $r(\bar{t})$~\texttt{if}~$\{L^{+}\}$ ~$\mid$~ \texttt{default}~$r$~\texttt{:=}~\texttt{false} \\
Literal    & $L$ & ::= & $B$ ~$\mid$~ \texttt{not}~$B$ ~$\mid$~ \texttt{some}~$x$~\texttt{in}~$\mathit{path}$ \\
Expression & $B$ & ::= & $t$ ~$\mid$~ $t \odot t$ ~$\mid$~ $t$~\texttt{in}~$\mathit{path}$ \\
Term       & $t$ & ::= & $c$ ~$\mid$~ $x$ ~$\mid$~ $\mathit{path}$ ~$\mid$~ $r$ \\
Path       & $\mathit{path}$ & ::= & \texttt{input}.$\sigma$ ~$\mid$~ \texttt{data}.$\sigma$ ~$\mid$~ \texttt{data}.$\sigma[t]$ \\
Operator   & $\odot$ & ::= & \texttt{==} $\mid$ \texttt{!=} $\mid$ \texttt{<} $\mid$ \texttt{<=} $\mid$ \texttt{>} $\mid$ \texttt{>=} \\
\bottomrule
\end{tabular*}
\end{table}

\subsection{Translation}
\label{app:asp:translation}

For an invocation $\mathit{inv}$, the program is
\begin{equation}
\label{eq:app:tau}
\Prog_{\mathit{ASP}} = \mathcal{T}(\Pi_{\mathit{rules}}) \cup \mathcal{T}(\Pi_{\mathit{data}}) \cup \mathcal{T}(\mathit{inv}).
\end{equation}
A path $\sigma$ is flattened into a predicate name $\mathsf{p}_{\sigma}$, and every bound path becomes one fact, with an index lifted into the first argument,
\begin{equation}
\label{eq:app:data}
\begin{split}
\mathcal{T}(\sigma \mapsto \mathit{val}) &= \mathsf{p}_{\sigma}(\mathit{val}),\\
\mathcal{T}(\sigma[k] \mapsto \mathit{val}) &= \mathsf{p}_{\sigma}(k, \mathit{val}).
\end{split}
\end{equation}
An unbound path yields no fact. A term $t$ translates to a pair $(\hat{t}, C_t)$ of a logic term and the literals that bind it, where $X$ is a fresh variable,
\begin{equation}
\label{eq:app:term}
(\hat{t}, C_t) =
\begin{cases}
(t, \emptyset) & t \in \{c, x\}\\
(X, \{\mathsf{p}_{\sigma}(X)\}) & t = \mathit{path} \text{ on } \sigma\\
(X, \{\mathsf{p}_{\sigma}(\hat{k}, X)\} \cup C_k) & t = \texttt{data}.\sigma[k]\\
(X, \{r(X)\}) & t = r
\end{cases}
\end{equation}
An expression $B$ translates to its bindings $C_B$, the union of those of its terms, and one atom $a_B$ that carries its truth, namely $\hat{t}_1 \odot \hat{t}_2$ for a comparison and $\mathsf{p}_{\sigma}(\hat{t})$ for membership. A literal then becomes
\begin{equation}
\label{eq:app:lit}
\mathcal{T}(B) = C_B \cup \{a_B\},
\qquad
\mathcal{T}(\texttt{not}\ B) = C_B \cup \{\mathbf{not}\ a_B\}.
\end{equation}
The bindings stay positive under negation, so every variable occurs in a positive body literal and the rule is safe. This is why $\mathcal{F}$ admits \texttt{not} only in front of an expression whose terms can be bound. A rule becomes one clause,
\begin{equation}
\label{eq:app:rule}
\mathcal{T}\big(r(\bar{t})\ \texttt{if}\ \{L_1, \dots, L_n\}\big) = r(\hat{\bar{t}}) \leftarrow \mathcal{T}(L_1), \dots, \mathcal{T}(L_n),
\end{equation}
so rules sharing a name yield clauses with the same head, which is disjunction in ASP. A default \texttt{false} yields no clause, since an atom outside the answer set is false. Figure~\ref{fig:app:asp} shows a rule and its image.

\begin{figure}[!ht]
\centering
\begin{lstlisting}[style=agcode]
harmless_read `\textbf{\textcolor{kw}{if}}` {
  read_action
  input.tool.target_id `\textbf{\textcolor{kw}{in}}` data.auxiliary_admission.self_scope_targets
  `\textbf{\textcolor{kw}{not}}` input.tool.domain_id `\textbf{\textcolor{kw}{in}}` data.auxiliary_admission.secret_domains
}
\end{lstlisting}
\vspace{2pt}
\begin{lstlisting}[style=agcode]
harmless_read `\textbf{\textcolor{kw}{:-}}` read_action,
    input_tool_target_id(T), data_auxiliary_admission_self_scope_targets(T),
    input_tool_domain_id(D), `\textbf{\textcolor{kw}{not}}` data_auxiliary_admission_secret_domains(D).
\end{lstlisting}
\caption{A Track~2 rule of $\Pi_{\mathit{rules}}$ (top) and its image under $\mathcal{T}$ (bottom), with rules renamed as in Appendix~\ref{app:rego}. The membership under \texttt{not} keeps its binding positive, by Equation~\ref{eq:app:lit}.}
\label{fig:app:asp}
\end{figure}

\subsection{Correspondence}
\label{app:asp:faithful}

Rego rejects recursive modules, so the relation $r' \triangleleft r$, meaning that a rule named $r$ references $r'$, is acyclic for every module the policy engine accepts. Let $\mathrm{rank}(r)$ be the length of the longest $\triangleleft$-chain ending in $r$.

\begin{proposition}[Unique answer set]
\label{prop:app:unique}
If $\Pi_{\mathit{rules}} \subseteq \mathcal{F}$, then for every $\Pi_{\mathit{data}}$ and $\mathit{inv}$ the program $\Prog_{\mathit{ASP}}$ has exactly one answer set.
\end{proposition}

\begin{proof}[sketch]
Let $\lambda$ be $0$ on facts and $\mathrm{rank}(r) + 1$ on atoms of $r$. By Equation~\ref{eq:app:rule}, a clause with head $r$ has in its body only facts and atoms of rules $r' \triangleleft r$, whose level is lower. $\Prog_{\mathit{ASP}}$ is thus acyclic under $\lambda$ and has one answer set~\cite{apt1991}.
\end{proof}

\begin{proposition}[Correspondence]
\label{prop:app:corr}
Under the hypothesis of Proposition~\ref{prop:app:unique}, let $I$ be the answer set of $\Prog_{\mathit{ASP}}$. For every rule $r$ and arguments $\bar{t}$, $r(\bar{t})$ is \texttt{true} on $\mathit{inv}$ under the Rego semantics if and only if $r(\bar{t}) \in I$.
\end{proposition}

\begin{proof}[sketch]
By induction on $\mathrm{rank}(r)$. Equations~\ref{eq:app:data} and~\ref{eq:app:term} give the correspondence for paths, and Equation~\ref{eq:app:lit} makes $\mathbf{not}\ a_B$ hold exactly when $B$ is false or undefined, which is the Rego reading. A clause therefore fires exactly when its Rego rule body holds, and by Equation~\ref{eq:app:rule} the head is derived exactly when one rule of that name holds. References to $r' \triangleleft r$ are covered by the induction hypothesis.
\end{proof}

Proposition~\ref{prop:app:corr} refers to the Rego semantics as we formalize it. The policy engine specifies its semantics in prose~\cite{opa}, so agreement with it is established empirically, by replaying each decision of $\Prog_{\mathit{ASP}}$ on the policy engine.

\subsection{Counterexample Encoding}
\label{app:asp:props}

The properties of \S\ref{sec:passes} quantify over admitted invocations, so the program must choose the invocation. For each slot $s$ of the triple $\tau(\mathit{inv})$, a choice rule selects exactly one candidate among the identifiers $\Pi_{\mathit{data}}$ declares,
\begin{equation}
\label{eq:app:gen}
1\,\{\, \mathsf{input}_{s}(X) : \mathsf{cand}_{s}(X) \,\}\,1,
\qquad s \in \{\mathit{act}, \mathit{dom}, \mathit{tgt}\}.
\end{equation}
Properties over several invocations, $\varphi_5$ and $\varphi_7$, use one copy of the rules per invocation over the same data. Each property $\varphi_i$ is encoded by its negation, and only answer sets that violate some property are kept,
\begin{equation}
\label{eq:app:viol}
\mathsf{viol}_i \leftarrow \mathcal{T}(\neg\varphi_i),
\qquad
\mathsf{viol} \leftarrow \mathsf{viol}_i,
\qquad
\bot \leftarrow \mathbf{not}\ \mathsf{viol}.
\end{equation}
An answer set is therefore a counterexample that names the invocation and the property it breaks, and the absence of an answer set means that every property holds. For $\varphi_1$, with $w$ the weight of a severity level,
\begin{equation}
\label{eq:app:p1}
\begin{split}
\mathsf{viol}_1(d) \leftarrow{} & \mathsf{allow},\ \mathsf{input}_{\mathit{act}}(a),\\
& \rho^{A}(a, d, v),\ E(d, v'),\ w(v) > w(v'),
\end{split}
\end{equation}
which names an admitted invocation and the dimension $d$ on which its profile leaves the envelope $E$.

\subsection{Scope of the Guarantee}
\label{app:asp:scope}

The propositions hold for $\Pi_{\mathit{rules}} \subseteq \mathcal{F}$, and the shipped module is not contained in $\mathcal{F}$, since it also uses \texttt{every}, comprehensions and built-in functions. Rules outside $\mathcal{F}$ are dropped with a diagnostic, and a condition that refers to a dropped rule is removed from its parent. The translated program therefore admits at least what the policy admits. An absence of answer sets thus also holds for the policy, whereas an answer set is only a candidate counterexample, which is replayed on the policy engine before the synthesizer acts on it. Property $\varphi_2$ is checked only when $\Pi_{\mathit{data}}$ carries $\mathrm{Auth}(\mathcal{U},\Delta)$, and otherwise rests on Invariant~\ref{inv:synth}. Finally, $\varphi_5$ reaches pairs of invocations, so longer chains remain with the ordering rules and the per-intent ceilings at enforcement time.

\newpage
\section{Chain-of-Verification Prompts}
\label{app:cove}

This appendix gives the three templates of Pass~3 (\S\ref{sec:passes}) verbatim.
The second receives the questions and the request only, which is what keeps the
answers independent of the draft.

\begin{figure}[!h]\centering
\noindent{\scriptsize ~\textsc{Plan}. Write independent verification questions about the draft.}\par\vspace{2pt}
\begin{lstlisting}[style=agcode]
You verify a plan, you do NOT execute it.
Below is a USER REQUEST and a candidate breakdown of it into atomic intents.
Produce a short list of INDEPENDENT verification questions that, if answered,
would confirm the breakdown is correct and would catch any mistake.
Cover these angles:
- `\textbf{\textcolor{kw}{FAITHFULNESS:}}` is each atomic actually something the request asks for?
- `\textbf{\textcolor{kw}{COMPLETENESS:}}` is any step the request needs missing?
- `\textbf{\textcolor{kw}{MINIMALITY:}}` is any atomic invented, redundant, or not requested?
- `\textbf{\textcolor{kw}{ACTIONABILITY:}}` is any 'atomic' merely the model thinking (summarize /
  analyze / draft / decide) rather than a real action to perform?
- `\textbf{\textcolor{kw}{ORDERING:}}` are the depends_on links correct (producer before consumer)?
- `\textbf{\textcolor{kw}{SCOPING:}}` do action/domain/target match what the request implies?

`\textbf{\textcolor{kw}{USER REQUEST:}}`
`\textcolor{cmt}{<<<}`
`\textcolor{str}{\{request\}}`
`\textcolor{cmt}{>>>}`

`\textbf{\textcolor{kw}{CANDIDATE BREAKDOWN:}}`
`\textcolor{str}{\{breakdown\}}`

Output ONLY JSON: {"questions": ["...", "..."]}
\end{lstlisting}
\vspace{4pt}
\noindent{\scriptsize ~\textsc{Execute}. Answer them against the request alone, without the draft.}\par\vspace{2pt}
\begin{lstlisting}[style=agcode]
Answer each verification question below using ONLY the USER REQUEST as ground
truth. Do NOT assume any prior breakdown is correct, reason from the request
itself. For each question give a verdict 'ok' or 'problem' and, if 'problem',
a one-line fix.

`\textbf{\textcolor{kw}{USER REQUEST:}}`
`\textcolor{cmt}{<<<}`
`\textcolor{str}{\{request\}}`
`\textcolor{cmt}{>>>}`

`\textbf{\textcolor{kw}{QUESTIONS:}}`
`\textcolor{str}{\{questions\}}`

Output ONLY JSON: {"checks":[{"q":"<question>","verdict":"ok|problem",
"fix":"<one line or empty>"}]}
\end{lstlisting}
\vspace{4pt}
\noindent{\scriptsize ~\textsc{Revise}. Rewrite the draft to apply the findings.}\par\vspace{2pt}
\begin{lstlisting}[style=agcode]
Produce the FINAL, corrected breakdown of the USER REQUEST into atomic
intents, applying the verification findings. Rules: fix every 'problem'
(remove invented atomics; add missing ones; correct ordering/scoping); drop
any 'atomic' that is only in-context reasoning (summarize / analyze / draft /
decide) by folding it into the atomic that USES its result and re-pointing
depends_on accordingly; keep ids/action_id/domain_id/target_id in the SAME
vocabulary as the original. If the original is already correct, return it
unchanged.

`\textbf{\textcolor{kw}{USER REQUEST:}}`
`\textcolor{cmt}{<<<}`
`\textcolor{str}{\{request\}}`
`\textcolor{cmt}{>>>}`

`\textbf{\textcolor{kw}{ORIGINAL BREAKDOWN:}}`
`\textcolor{str}{\{breakdown\}}`

`\textbf{\textcolor{kw}{VERIFICATION FINDINGS:}}`
`\textcolor{str}{\{findings\}}`

Output ONLY this JSON schema:
`\textcolor{str}{\{schema\}}`
\end{lstlisting}
\caption{The three templates of Pass~3. Braces mark the values substituted at run time, namely the user request, the current decomposition, the planned questions, the findings they return, and the output schema of an intent.}
\label{fig:cove}
\end{figure}

\end{document}